\PassOptionsToPackage{table}{xcolor}
\documentclass[sigconf, nonacm]{e8q-acmart}
\makeatletter
\newif\if@restonecol
\makeatother
 
\usepackage[linesnumbered,ruled,vlined]{algorithm2e}
\SetKwComment{Comment}{// }{}

\usepackage{amsmath,amssymb,amsthm}
\usepackage{enumitem}
\usepackage{multicol}
\usepackage{multirow}
\usepackage{float}
\usepackage{balance}
\usepackage{bm}
\usepackage[normalem]{ulem}
\usepackage[table]{xcolor}
\usepackage{makecell}
\usepackage{tabularx}
\usepackage{booktabs}
\usepackage{CJKutf8}
\usepackage{array}
\usepackage{pifont}
\usepackage{bbding}
\usepackage{graphicx}
\usepackage{hhline}
\usepackage{hyperref}
\usepackage{subcaption}
\usepackage{multirow}

\definecolor{buildcol}{RGB}{225,235,247}
\definecolor{ivfcol}{RGB}{219,238,226}
\definecolor{pqcol}{RGB}{228,228,232}
\definecolor{e8qrow}{RGB}{234,240,247}   
\definecolor{e8qcol}{RGB}{225,235,247}   
\definecolor{grpA}{RGB}{234,240,247}     
\definecolor{grpB}{RGB}{228,242,238}     
\definecolor{grpC}{RGB}{243,240,234}     

\newcommand{\sym}[2][1.25]{\raisebox{0.15ex}{\scalebox{#1}{#2}}}

\newcommand{\cmark}{\sym{\textcolor{green!60!black}{\ding{51}}}} 
\newcommand{\xmark}{\sym{\textcolor{red!70!black}{\ding{55}}}} 

\definecolor{deepPink}{RGB}{204,0,102}

\newtheorem{theorem}{\textbf{Theorem}}

\newcommand{\Egt}{\mathcal{C}_{E_8}}

\newcommand{\sift}{\texttt{SIFT}\xspace}
\newcommand{\deep}{\texttt{Deep}\xspace}

\newcommand{\glove}{\texttt{GloVe}\xspace}
\newcommand{\gist}{\texttt{GIST}\xspace}
\newcommand{\tin}{\texttt{Tiny}\xspace}
\newcommand{\openai}{\texttt{OpenAI}\xspace}

\newcommand{\turboquant}{\texttt{TurboQuant}\xspace}
\newcommand{\rabitq}{\texttt{RaBitQ}\xspace}
\newcommand{\saq}{\texttt{SAQ}\xspace}
\newcommand{\pq}{\texttt{PQ}\xspace}

\newcommand{\ourMethod}{\texttt{E8Q}\xspace}
\newcommand{\ourFS}{\texttt{E8Q-FS}\xspace}
\newcommand{\rabitqFS}{\texttt{RaBitQ-FS}\xspace}
\newcommand{\pqFS}{\texttt{PQ-FS}\xspace}

\newcommand\vldbdoi{XX.XX/XXX.XX}
\newcommand\vldbpages{XXX-XXX}
\newcommand\vldbvolume{14}
\newcommand\vldbissue{1}
\newcommand\vldbyear{2020}
\newcommand\vldbauthors{\authors}
\newcommand\vldbtitle{\shorttitle} 
\newcommand\vldbavailabilityurl{URL_TO_YOUR_ARTIFACTS}
\newcommand\vldbpagestyle{plain} 

\AtBeginDocument{%
  }

\begin{document}
\begin{CJK*}{UTF8}{gbsn}


\pagenumbering{arabic}

\title{E8Q: Near-Optimal Low-Bit Vector Quantization Leveraging $E_8$ Lattice Geometry for Fast Vector Search}

\author{Shuhang Lu}
\affiliation{
  \institution{Shanghai Jiao Tong Univ.}
  \country{}
}
\email{ts1989@sjtu.edu.cn}

\author{Yitong Song}
\authornote{Corresponding author.}
\affiliation{
  \institution{Hong Kong Baptist Univ.}
  \country{}
}
\email{yitong\_song@hkbu.edu.hk}

\author{Pengcheng Zhang}
\affiliation{
  \institution{Tencent Inc.}
  \country{}
}
\email{petrizhang@tencent.com}

\author{Minghui Jiang}
\affiliation{
  \institution{Shanghai Jiao Tong Univ.}
  \country{}
}
\email{tuanzi7@sjtu.edu.cn}

\author{Jianliang Xu}
\affiliation{
  \institution{Hong Kong Baptist Univ.}
  \country{}
}
\email{xujl@comp.hkbu.edu.hk}

\author{Xuanhe Zhou}
\affiliation{\institution{{Shanghai Jiao Tong Univ.}}\country{}}
\email{{zhouxuanhe@sjtu.edu.cn}}

\author{Fan Wu}
\affiliation{\institution{{Shanghai Jiao Tong Univ.}}\country{}}
\email{{fwu@cs.sjtu.edu.cn }}

\begin{abstract}
Vector quantization is widely used in vector search systems to reduce storage and computation costs by encoding high-dimensional vectors into compact representations. However, existing quantizers fail to simultaneously provide (1) training-free joint multi-dimensional codebooks, (2) high quantization similarity with strong optimality guarantees, (3) unbiased and FastScan-friendly distance estimation with tight error bounds, and (4) native sub-bit compression. In particular, they are mainly designed for high-accuracy vector quantization using multiple bits per dimension (bpd) and generally cannot operate below 1 bpd.

To address these limitations, we propose \ourMethod, a low-bit directional quantizer based on the roots of the $E_8$ lattice that addresses all four aspects. For codebook design, it uses a geometrically well-distributed $E_8$ root codebook to quantize each 8D subvector, enabling high-quality 1-bit quantization without training. For theoretical guarantees, we prove that its expected quantization similarity reaches {0.825}, the highest known for 1-bit quantizers and at least {95.26\%} of the global optimum. For search performance, \ourMethod provides unbiased distance estimates with a provably tight error bound. We further develop \ourFS, a FastScan-friendly variant enabling parallel lookups on SIMD-register-resident tables. For compression, \ourMethod uses block-wise codeword selection to natively support bit rates as low as 0.5 bpd while limiting quantization-quality loss. Experiments show that \ourMethod can improve query throughput by up to 77.8\% over the strongest baselines at 99.07\% recall. At 0.5 bpd, \ourMethod improves the achievable recall by up to 10.83\%.
\end{abstract}


  


\maketitle

\pagestyle{\vldbpagestyle}
\begingroup\small\noindent\raggedright\textbf{PVLDB Reference Format:}\\
\vldbauthors. \vldbtitle. PVLDB, \vldbvolume(\vldbissue): \vldbpages, \vldbyear.\\
\href{https://doi.org/\vldbdoi}{doi:\vldbdoi}
\endgroup
\begingroup
\renewcommand\thefootnote{}\footnote{\noindent
This work is licensed under the Creative Commons BY-NC-ND 4.0 International License. Visit \url{https://creativecommons.org/licenses/by-nc-nd/4.0/} to view a copy of this license. For any use beyond those covered by this license, obtain permission by emailing \href{mailto:info@vldb.org}{info@vldb.org}. Copyright is held by the owner/author(s). Publication rights licensed to the VLDB Endowment. \\
\raggedright Proceedings of the VLDB Endowment, Vol. \vldbvolume, No. \vldbissue\ %
ISSN 2150-8097. \\
\href{https://doi.org/\vldbdoi}{doi:\vldbdoi} \\
}\addtocounter{footnote}{-1}\endgroup

\ifdefempty{\vldbavailabilityurl}{}{
\vspace{.3cm}
\begingroup\small\noindent\raggedright\textbf{PVLDB Artifact Availability:}\\
The source code and related artifacts are publicly available at \url{https://github.com/LuShuhang/E8Q/}.
\endgroup
}



\section{Introduction}
\label{sec:Introduction}
Vector quantization compresses high-dimensional floating-point vectors into compact representations using a carefully designed codebook, while allowing vector distances to be efficiently estimated directly in the compressed domain. By substantially reducing storage and computational costs, it plays a critical role in lowering the memory footprint of large-scale vector collections and accelerating approximate nearest neighbor search (ANNS)~\cite{diskann,starling,PipeANN,ourEA,trim,DCOBenchmark}. It has therefore been widely adopted by modern vector databases and search systems~\cite{Milvus,starrocks,Elasticsearch,meta-faiss,pinecone,TEngineDBV,BlendHouse,qdrant,weaviate,vs4future}.

\begin{table}[t]
\centering
\caption{Comparison of representative quantization methods.
``${\boldsymbol{\uparrow}}$'': Higher is better;
``--'': Inapplicable;
``\xmark'': Unsupported.}
\vspace{-0.15in}
\label{tab:comparison}
\small
\setlength{\tabcolsep}{3pt}
\renewcommand{\arraystretch}{1.02}

\resizebox{\linewidth}{!}{%
\begin{tabular}{lccccc}
\toprule

\multirow{2}{*}{\textbf{Aspect \textbackslash \;Method}}
& \multicolumn{2}{c}{\textbf{Scalar Quan.}}
& \textbf{Product Quan.}
& \multicolumn{2}{c}{\textbf{Directional Quan.}} \\

\cmidrule(lr){2-3}
\cmidrule(lr){4-4}
\cmidrule(lr){5-6}

& \textbf{SQ}
& \textbf{TurboQuant}
& \textbf{PQ}
& \textbf{RaBitQ}
& \textbf{\ourMethod (Ours)} \\

\midrule

\multicolumn{6}{l}{\textit{\textbf{Codebook Design}}} \\[1.5pt]

\rowcolor{e8qrow}
Quan. Unit
& 1D
& 1D
& Configurable
& 1D
& 8D \\

Geometric Basis
& --
& --
& \begin{tabular}[c]{@{}c@{}}Cluster\\ Centroids\end{tabular}
& \begin{tabular}[c]{@{}c@{}}Hypercube \\Vertices\end{tabular}
& \begin{tabular}[c]{@{}c@{}}$E_8$ Lattice \\Roots\end{tabular} \\

\rowcolor{e8qrow}
Joint Multi-Dim. Quan.
& \xmark
& \xmark
& \cmark
& \xmark
& \cmark \\

Training-Free
& \cmark
& \cmark
& \xmark
& \cmark
& \cmark \\

\midrule

\multicolumn{6}{l}{\textit{\textbf{Theoretical Quan. Quality}}} \\[1.5pt]

\rowcolor{e8qrow}
\shortstack[l]{Expected Quan. Similarity
${\boldsymbol{\uparrow}}$}
& \xmark
& \xmark
& \xmark
& $0.798$
& \textbf{{0.825}} \\

\shortstack[l]{Worst-Case Quan. Similarity (8D)
${\boldsymbol{\uparrow}}$}
& \xmark
& \xmark
& \xmark
& $0.354$
& \textbf{0.707} \\

\rowcolor{e8qrow}
Optimality Guarantee
& \xmark
& \begin{tabular}[c]{@{}c@{}}Distortion\\Near-Opt.\end{tabular}
& \xmark
& \begin{tabular}[c]{@{}c@{}}Asymptotic\\Near-Opt.\end{tabular}
& \begin{tabular}[c]{@{}c@{}}\textbf{$\geq$ {95.26}\%}\\\textbf{of Opt.}\end{tabular} \\

\midrule

\multicolumn{6}{l}{\textit{\textbf{Search Performance}}} \\[1.5pt]

\rowcolor{e8qrow}
Unbiased Distance Estimator
& \xmark
& \cmark
& \xmark
& \cmark
& \cmark \\

Distance Error Bound (w.h.p.)
& \xmark
& \xmark \textsuperscript{\textdagger}
& \xmark
& \cmark
& \cmark~\textbf{(Tighter)} \\

\rowcolor{e8qrow}
Native FastScan Support
& --
& --
& \cmark
& \cmark
& \cmark \\

\midrule

\multicolumn{6}{l}{\textit{\textbf{Compression Capability}}} \\[1.5pt]

\rowcolor{e8qrow}
Typical Bit Rate (bpd)
& $4/8$
& $2/4$
& Configurable
& $1(/4/8)$
& $0.5\text{--}1$ \\

Native Sub-Bit Support
& \xmark
& \xmark
& \cmark
& \xmark
& \cmark \\

\bottomrule
\end{tabular}%
}

\vspace{1pt}
\parbox{\linewidth}{%
\footnotesize
\raisebox{0.2ex}{\scriptsize\textdagger}
Its bound applies only in expectation, without specifying an explicit error range~\cite{block-sphere}. 
}

\vspace{-0.2in}
\end{table}

\noindent
\textbf{Existing Methods and Limitations.}
Widely used quantization methods mainly fall into three categories:
\emph{scalar quantization}~\cite{SQ,LVQ,turboquant,lvq-stream},
\emph{product quantization}~\cite{pq,OPQ,AQ,CQ,LSQpp,RQ}, and
\emph{directional quantization}~\cite{RaBitQ,RaBitQ2,SAQ}.
Table~\ref{tab:comparison} compares representative methods across four key aspects: codebook design, theoretical quantization quality, search performance, and compression capability.

\noindent
\emph{\ding{182} \uline{Scalar Quantization.}}
Classic SQ~\cite{SQ} uniformly maps each floating-point dimension to a compact scalar value. For example, values in $[26.8, 104.4]$ can be uniformly quantized into 16 levels, encoded as integers in $[0, 15]$ with 4 bits. Building on SQ, TurboQuant~\cite{turboquant} further randomly rotates the vector and applies non-uniform scalar quantization to each rotated dimension, achieving theoretically near-optimal distortion.  
Such methods are easy to implement and deliver satisfactory search performance through SIMD-accelerated distance computation (without relying on FastScan). However, they (1) quantize dimensions independently and thus cannot exploit cross-dimensional correlations, (2) provide no explicit guarantees on quantization similarity or bounds on distance-estimation errors, and (3) typically use multiple bits per dimension (bpd) for high accuracy and generally cannot operate below 1 bpd.

\noindent
\emph{\ding{183} \uline{Product Quantization.}}
PQ~\cite{pq} partitions each vector into subvectors, learns a codebook of cluster centroids for each subspace, and encodes each subvector by its nearest-centroid index. This joint multi-dimensional quantization enables flexible compression and efficient distance estimation via FastScan. However, PQ (1) incurs substantial codebook-training overhead and (2) provides no theoretical guarantees on quantization similarity or distance estimates, resulting in unstable performance (as evaluated in Section~\ref{sec:exp:fastscan}).

\begin{figure}[t]
    \centering
    \includegraphics[width=\linewidth]{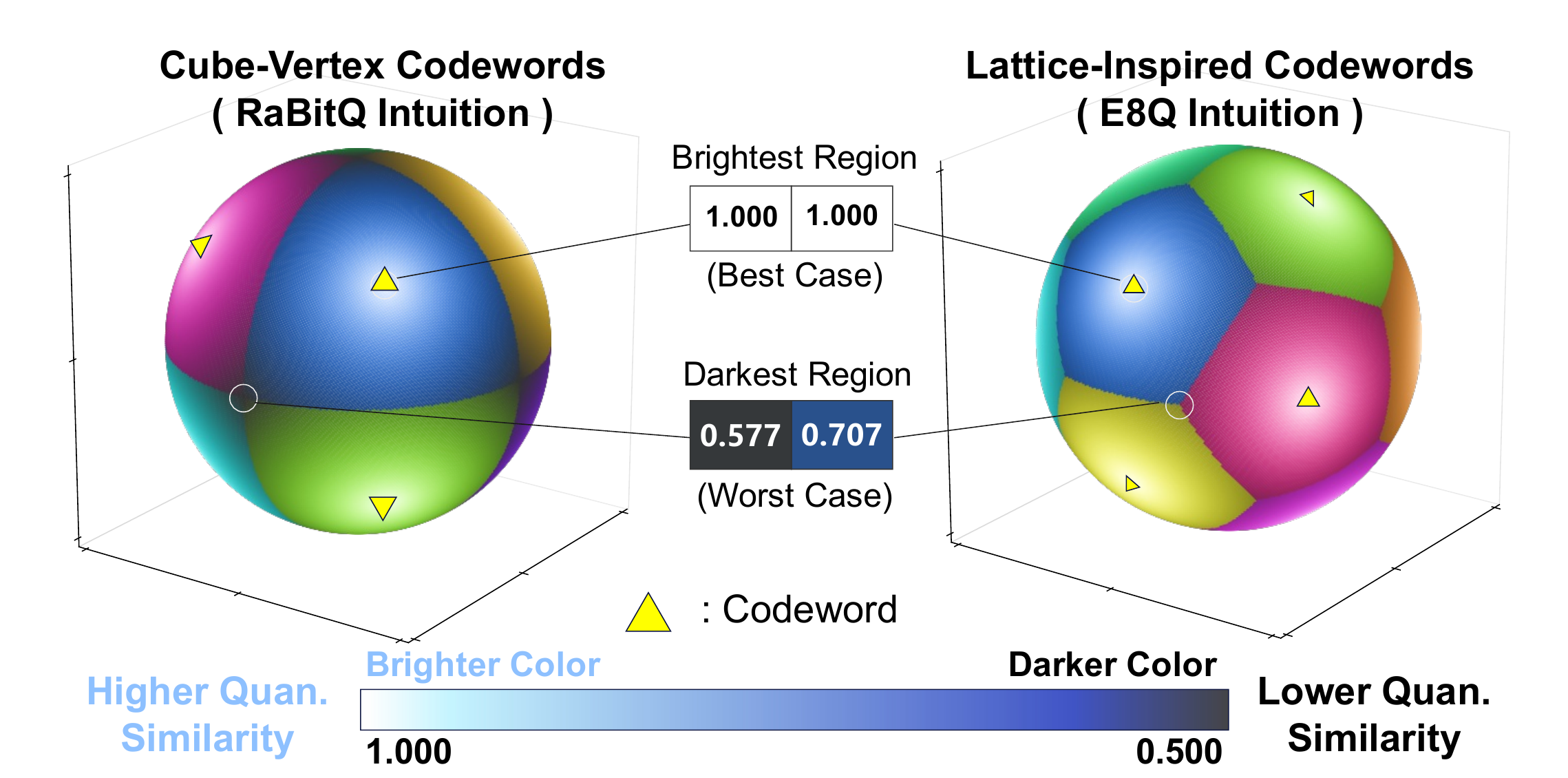}
    \vspace{-0.3in}
    \caption{A 3D toy illustration of codebook geometry.
    Note that in 8D, the worst-case similarity is 0.354 for cube-vertex codewords versus 0.707 for lattice-inspired codewords.}
    \vspace{-0.15in}
    \label{fig:intro-compare}
\end{figure}

\noindent
\emph{\ding{184} \uline{Directional Quantization.}}
RaBitQ~\cite{RaBitQ} quantizes a vector's direction using a randomly rotated hypercube-vertex codebook while storing its norm separately. It provides theoretical guarantees on quantization similarity and supports FastScan-friendly, unbiased distance estimation with a provable error bound, making it a state-of-the-art quantizer. However, (1) as the 3D intuition shown in Figure~\ref{fig:intro-compare}, its cube-vertex codebook yields low quantization similarity for vectors in certain directions (i.e., the dark regions), limiting its worst-case and expected quantization similarities, and (2) it operates at least 1 bpd, preventing sub-bit (< 1 bpd) quantization.

{Our goal is to jointly address four aspects: (1) codebook design: training-free, joint multi-dimensional quantization; (2) theoretical quality: high expected and worst-case similarity with strong optimality guarantees; (3) search performance: unbiased distance estimation, tight error bounds, and FastScan support; and (4) compression: native sub-bit quantization.} In particular, most existing methods target high-accuracy quantization using multiple bits per dimension. However, as vector collections grow and vector search increasingly shifts toward memory-constrained settings, such as on-device applications~\cite{MicroNN,LEANN} and GPU-resident search~\cite{cagra,song,gpupg}, the demand for \emph{low-bit vector quantization} with extreme compression is increasing. However, achieving native high-quality sub-bit quantization via codebook design, without pretraining-based dimensionality
reduction (e.g., PCA), remains challenging.


\noindent
\textbf{Our Methodology.}
Motivated by these limitations, we propose \ourMethod, a low-bit directional quantizer using the \emph{$E_8$ lattice roots}~\cite{E8Q1,E8Q2} as its codebook that jointly addresses all four aspects. It comprises (1) a 1-bit $E_8$ quantizer, (2) a FastScan-friendly variant, and (3) a native extension to $0.5\text{--}1$ bpd, as detailed below.

\noindent
\ding{182} \emph{\uline{$E_8$ Lattice Quantizer.}}
\ourMethod partitions each vector into 8-dimensional (8D) subvectors and quantizes each to its nearest codeword in a {256}-codeword codebook {formed from the $E_8$ root directions and the coordinate axes}. Since $2^8={256}$, each 8D subvector is represented by one 8-bit index, yielding an average of 1 bpd. The indices of all 8D subvectors are then concatenated to form the final quantized code. These codewords form a favorable directional codebook with improved geometric coverage. As shown in Figure~\ref{fig:intro-compare}, \ourMethod matches RaBitQ's best-case similarity while substantially improving the worst-case similarity. We further prove that \ourMethod achieves an expected quantization similarity of {0.825} (Theorem~\ref{theo:high-dimensional-similarity}), exceeding RaBitQ's 0.798 and reaching at least {95.26}\% of the global optimum (Theorem~\ref{theo:optimality}).
The higher similarity further translates into a tighter distance error bound, only {90.67}\% of RaBitQ's (Theorem~\ref{theo:error-radius}).


\noindent
\ding{183} \emph{\uline{FastScan-Friendly Variant.}} 
{
\ourMethod estimates vector distances through query-to-codeword LUT lookups. FastScan~\cite{FastScan1,FastScan2} accelerates this process by keeping small LUTs in SIMD registers and performing parallel lookups. However, its 8-bit code per 8D subvector requires a 256-entry LUT. With 8 bits per entry, this occupies 256 bytes, exceeding typical SIMD register capacities of 16--64 bytes. Moreover, SIMD instruction sets support different lookup sizes, motivating flexible code layouts.
To address this, we develop \ourFS based on \emph{codeword unification and code decomposition}. It first transforms codewords with different coordinate patterns into a unified, symmetric representation. It then exploits this symmetry to design three code layouts, each replacing the original 256-entry LUT with two LUTs of 64, 32, or 16 entries. These layouts accommodate different SIMD lookup capabilities, enabling efficient FastScan across x86 AVX-512, x86 AVX2, and ARM NEON.} 

\noindent
\ding{184} \emph{\uline{Native Sub-Bit Extension.}} 
Existing quantizers typically operate at 1 bpd or above. \ourMethod natively supports lower bit rates by exploiting the symmetry of its $E_8$ codewords to construct smaller codebooks (and thus the bits required per subvector) while preserving balanced directional coverage. Specifically, it partitions the codewords into carefully designed blocks, each individually exhibiting strong balance across dimensions in a highly symmetric manner, and selects the required number of blocks for the target bit rate. This structured selection limits the loss in quantization quality, while enabling \ourMethod to operate at bit rates as low as 0.5 bpd.

Table~\ref{tab:comparison} shows that \ourMethod offers advantages across all four aspects and, to the best of our knowledge, achieves the \textit{highest} expected quantization similarity among existing directional quantizers. Our main contributions are:
\begin{itemize} [leftmargin=*,topsep=2pt,itemsep=2pt,parsep=0pt]
    \item {We propose \ourMethod, a directional quantizer whose codebook is constructed from the $E_8$ lattice roots for high-quality 1-bit vector quantization. We derive its theoretical  quantization similarities and establish strong optimality guarantees.}
    
    \item We develop \ourFS, a FastScan-friendly variant of \ourMethod that employs codeword unification and code decomposition for efficient register-resident LUT lookups.
    
    \item We further extend \ourMethod to natively support sub-bit quantization via block-wise codeword selection, preserving balanced directional coverage at bit rates as low as 0.5 bpd.
    

    \item Experiments show that \ourMethod improves query throughput by up to 77.8\% over the strongest baselines at 99.07\% recall. At 0.5 bpd, \ourMethod improves the achievable recall by up to 10.83\%.
\end{itemize}

\section{Preliminaries}
\label{sec:Preliminaries}
This section introduces vector search and reviews the SOTA method
RaBitQ~\cite{RaBitQ} as preliminaries for \ourMethod.

\noindent
\textbf{Vector Search.} Given a query vector $q$, vector search aims to retrieve its top-$k$ nearest neighbors from a dataset $\mathcal{D}$. Formally, it returns a subset $\mathcal{R}_{knn}\subseteq\mathcal{D}$ with $|\mathcal{R}_{knn}|=k$, such that $\Gamma(v,q)\leq\Gamma(o,q)$, $\forall v\in\mathcal{R}_{knn},~\forall o\in\mathcal{D}\setminus\mathcal{R}_{knn}$, where $\Gamma(\cdot,\cdot)$ denotes a distance metric, such as Euclidean distance and inner product. Owing to the curse of dimensionality, exact search becomes prohibitively expensive in high-dimensional spaces, which motivates approximate nearest neighbor search (ANNS)~\cite{HNSW,NSG,trim,NSSG,unify,Mesh,CLIP,tau-MNG}. The search quality is measured by $Recall@k = |\mathcal{R}_{knn} \cap \mathcal{R}_{ann}|/k$, where $\mathcal{R}_{knn}$ and $\mathcal{R}_{ann}$ are the exact and approximate results, respectively.

\noindent
\textbf{RaBitQ Overview.}
RaBitQ quantizes a $d$-dimensional vector into a $d$-bit binary code for efficient distance estimation. 
We next describe its designs in three main aspects.

\noindent \ding{182} 
\uline{Index Construction.}
Given a raw data vector $\mathbf{o}_r$ and a centroid vector $\mathbf{c}_r$, RaBitQ first normalizes the residual as
$\mathbf{o}:=\frac{\mathbf{o}_r-\mathbf{c}_r}{\|\mathbf{o}_r-\mathbf{c}_r\|}$.
It then constructs a hypercube codebook
$\mathbf{C}= \{+1/\sqrt{d},-1/\sqrt{d}\}^{d}$,
and randomly rotates it using an orthogonal matrix $P$~\cite{orthogonal}, yielding the random codebook
$\mathbf{C}_r=\{P\mathbf{x}\mid\mathbf{x}\in\mathbf{C}\}$.
Each normalized vector $\mathbf{o}$ is quantized to its nearest codeword
$\bar{\mathbf{o}}\in\mathbf{C}_r$, i.e., maximizing
$\langle\mathbf{o},P\mathbf{x}\rangle$ over $P\mathbf{x}\in\mathbf{C}_r$.
Since $P$ is orthogonal, we have 
$\langle\mathbf{o},P\mathbf{x}\rangle
=\langle P^{-1}\mathbf{o},\mathbf{x}\rangle$. So the maximization can instead be performed over $\mathbf{x}\in\mathbf{C}$ with
$P^{-1}\mathbf{o}$.
Since each coordinate of $\mathbf{x}$ is either $+1/\sqrt{d}$ or
$-1/\sqrt{d}$, the inner product is maximized by matching the sign of each
coordinate of $\mathbf{x}$ to the corresponding coordinate of
$P^{-1}\mathbf{o}$.
RaBitQ therefore encodes this sign pattern as a $d$-bit binary code
$\bar{\mathbf{x}}_b\in\{0,1\}^{d}$, using 1 bpd.

\noindent \ding{183} 
\uline{Query Processing.}
Given a raw query vector $\mathbf{q}_r$, RaBitQ similarly normalizes it as
$\mathbf{q}:=\frac{\mathbf{q}_r-\mathbf{c}_r}{\|\mathbf{q}_r-\mathbf{c}_r\|}$.
The squared Euclidean distance between $\mathbf{q}_r$ and $\mathbf{o}_r$ is then decomposed as
\begin{align}
\label{eq:distance-decomposition}
\|\mathbf{o}_r-\mathbf{q}_r\|^2
=
\|\mathbf{o}_r-\mathbf{c}_r\|^2
+
\|\mathbf{q}_r-\mathbf{c}_r\|^2
-
2\|\mathbf{o}_r-\mathbf{c}_r\|
\|\mathbf{q}_r-\mathbf{c}_r\|
\langle\mathbf{q},\mathbf{o}\rangle.
\end{align}
Since $\|\mathbf{o}_r-\mathbf{c}_r\|$ can be precomputed offline and
$\|\mathbf{q}_r-\mathbf{c}_r\|$ is shared across data vectors,
distance estimation reduces to estimating
$\langle\mathbf{q},\mathbf{o}\rangle$.
RaBitQ estimates this inner product by
$\langle\bar{\mathbf{o}},\mathbf{q}\rangle/
\langle\bar{\mathbf{o}},\mathbf{o}\rangle$,
with the following error bound:
\vspace{-0.1in}
\begingroup
\small
\begin{equation*}
\left|
\frac{\langle \bar{\mathbf{o}}, \mathbf{q} \rangle}
{\langle \bar{\mathbf{o}}, \mathbf{o} \rangle}
-
\langle \mathbf{o}, \mathbf{q} \rangle
\right|
\le
\sqrt{
\frac{
1-\langle \bar{\mathbf{o}}, \mathbf{o} \rangle^{2}
}{
\langle \bar{\mathbf{o}}, \mathbf{o} \rangle^{2}
}
}
\cdot
\frac{\epsilon_{0}}{\sqrt{d-1}},
\qquad \text{w.h.p.}
\end{equation*}
\endgroup
where $\epsilon_{0}$ controls the failure probability.
Since $\langle\bar{\mathbf{o}},\mathbf{o}\rangle$ can be precomputed offline,
only $\langle\bar{\mathbf{o}},\mathbf{q}\rangle$ needs to be evaluated at query time.
Using the stored binary code $\bar{\mathbf{x}}_b$ and $\mathbf{q}'=P^{-1}\mathbf{q}$,
the numerator can be computed as
$
\langle\bar{\mathbf{o}},\mathbf{q}\rangle
=
\frac{2}{\sqrt{d}}
\langle \bar{\mathbf{x}}_b, \mathbf{q}'\rangle
-
\frac{1}{\sqrt{d}}
\sum_{i=1}^{d}\mathbf{q}'[i].
$
The second term depends only on the query and is shared across all data vectors.

\noindent \ding{184}
\underline{FastScan Acceleration.}
The computation of $\langle \bar{\mathbf{x}}_b,\mathbf{q}'\rangle$ can be further accelerated using FastScan.
Specifically, $\bar{\mathbf{x}}_b$ and $\mathbf{q}'$ are partitioned into $n_{\mathrm{L}}$ corresponding subvectors, denoted by $\mathbf{q}'^{(i)}$ and $\bar{\mathbf{x}}_b^{(i)}$, respectively. For each query subvector $\mathbf{q}'^{(i)}$, $\mathrm{LUT}_i$ stores its inner products with all possible sub-codes, so that the full inner product is obtained by lookup and accumulation:
$\langle\mathbf{q}',\bar{\mathbf{x}}_b\rangle
=\sum_{i=0}^{n_{\mathrm{L}}-1}
\mathrm{LUT}_i[\bar{\mathbf{x}}_b^{(i)}]$.
To ensure that each LUT fits entirely within a SIMD register, it typically uses 4-dimensional subvectors, where each $\bar{\mathbf{x}}_b^{(i)}$ is a 4-bit code with $2^4=16$ possible values. With 8 bits per LUT entry, each LUT occupies only 128 bits, enabling efficient register-resident lookup.

\section{E8 Lattice Quantizer}
\label{sec:E8Q}
This section presents the 1-bit quantization principle of \ourMethod. 
{It retains RaBitQ's normalization, random rotation, and unbiased inner-product estimator~\cite{RaBitQ}, but replaces its dimension-wise hypercube quantization with 8-dimensional (8D) block-wise quantization using a codebook derived from the $E_8$ lattice roots.} Specifically, given a raw input vector $\mathbf{o}_r$, \ourMethod first normalizes it in the same manner as RaBitQ to obtain a unit vector $\mathbf{o}$. If its dimensionality is not divisible by 8, \ourMethod zero-pads $\mathbf{o}$ to the next multiple of 8, with $d$ denoting the resulting dimensionality.
It then applies a random rotation to obtain the rotated vector
$\tilde{\mathbf{o}}=P^{-1}\mathbf{o}$
and partitions $\tilde{\mathbf{o}}$ into $L=d/8$ 8D blocks:
$
\tilde{\mathbf{o}}
=
(
\tilde{\mathbf{o}}^{(0)},
\tilde{\mathbf{o}}^{(1)},
\cdots,
\tilde{\mathbf{o}}^{(L-1)}
)
$,
where $\tilde{\mathbf{o}}^{(i)}\in\mathbb{R}^{8}$ denotes the subvector in the $i$-th block. For each block, \ourMethod maps the subvector to its nearest codeword in the $E_8$ codebook $\mathbf{C}_{\mathrm{E8}}$:
$
\bar{\mathbf{o}}^{(i)}
=
\arg\max_{\mathbf{c}\in\mathbf{C}_{\mathrm{E8}}}
\left\langle
\mathbf{c},
\tilde{\mathbf{o}}^{(i)}
\right\rangle.
$
Since \ourMethod quantizes vector directions, we concatenate the block-wise outputs and normalize the result onto the unit sphere:
$
\mathcal{Q}_{E8}(\mathbf{o})
=
(
\bar{\mathbf{o}}^{(0)},
\bar{\mathbf{o}}^{(1)},
\cdots,
\bar{\mathbf{o}}^{(L-1)}
)/\sqrt{L}
$,
ensuring
$
\|\mathcal{Q}_{E8}(\mathbf{o})\|=1.
$

We first introduce the $E_8$ codebook (Section~\ref{sec:codebook}) and then describe how each 8D subvector is quantized (Section~\ref{sec:encoding}). We then analyze the quantization quality (Section~\ref{sec:quantization-analysis}), and finally present its distance estimator for query processing (Section~\ref{sec:distance-estimator}).

\subsection{\ourMethod Codebook}
\label{sec:codebook}

\noindent
\ourMethod uses the 240 roots of the $E_8$ lattice~\cite{E8Q1,E8Q2} {together with 16 axis directions} to form the codebook for each 8D subspace.
The $E_8$ lattice is a highly symmetric 8D lattice that achieves the densest sphere packing. In this packing, each sphere touches 240 neighbors. This is the 8D \emph{kissing number}, i.e., the maximum number of non-overlapping equal spheres that can simultaneously touch a central sphere. Equivalently, each lattice point has 240 nearest neighbors, and the 240 vectors from the point to these neighbors form the 240 \emph{roots} of the $E_8$ lattice~\cite{E8Q1,E8Q2}. 
The roots fall into two types:

\begin{itemize} [leftmargin=*,topsep=2pt,itemsep=2pt,parsep=0pt]

\item
\textbf{Type-I roots (112 vectors):}
Each Type-I root has exactly 2 nonzero coordinates, each taking a value of $\pm1$, while the remaining 6 coordinates are zero, e.g., $(1,-1,0,0,0,0,0,0)$. There are $\binom{8}{2} \times 2^2 = 112$ such roots. Formally,
\begingroup
\small
\begin{equation*}
\mathcal{R}_{\mathrm{I}}
=
\left\{
\mathbf{r}\in\{0,\pm1\}^{8}
\mid
\|\mathbf{r}\|_0=2
\right\}, |\mathcal{R}_{\mathrm{I}}|=112.
\end{equation*}
\endgroup

\item
\textbf{Type-II roots (128 vectors):}
Each Type-II root has 8 coordinates taking values in
$\left\{\pm\frac12\right\}$,
with an even number of negative coordinates, e.g., 
$
\left(
-\frac12,
-\frac12,
\frac12,
\frac12,
\frac12,
\frac12,
\frac12,
\frac12
\right)
$.
The total number of such roots is $2^8/2=2^7=128$. Formally,
\begingroup
\small
\begin{equation*}
\mathcal{R}_{\mathrm{II}}
=
\left\{
\mathbf{r}
\in
\left\{\pm\frac12\right\}^{8}
\;\middle|\;
\prod_{i=1}^{8}
\operatorname{sign}(r_i) = 1
\right\}, |\mathcal{R}_{\mathrm{II}}|
= 128.
\end{equation*}
\endgroup

\end{itemize}

Both Type-I and Type-II roots have the same norm $\sqrt{2}$.
{To fully utilize the 8-bit encoding space,
we introduce 16 additional axis-aligned vectors, 
referred to as \textbf{Type-III roots}:
$\mathcal{R}_{\mathrm{III}}=
\{\pm\sqrt{2}\,\mathbf{e}_j\mid j=1,\ldots,8\}$,
where $\mathbf{e}_j$ is the $j$-th standard basis vector.}
Accordingly, we normalize {all 256 roots}
to unit length and define the \ourMethod codebook for each 8D subspace as
\vspace{-0.05in}
\begingroup
\small
\begin{equation*}
\mathbf{C}_{\mathrm{E8}}
=
\left\{
\frac{\mathbf{r}}{\sqrt{2}}
\;\middle|\;
\mathbf{r}
\in
\mathcal{R}_{\mathrm{I}}
\cup
\mathcal{R}_{\mathrm{II}}
{\cup\mathcal{R}_{\mathrm{III}}}
\right\},
\quad
|\mathbf{C}_{\mathrm{E8}}|
=
{256}.
\end{equation*}
\endgroup

\subsection{Data Vector Quantization}
\label{sec:encoding}

During quantization, each 8D subvector $\tilde{\mathbf{o}}^{(i)}$ is mapped to the index of its nearest codeword in $\mathbf{C}_{\mathrm{E8}}$, equivalent to identifying the root with the maximum inner product with $\tilde{\mathbf{o}}^{(i)}$.
Since the {three} root types have fixed structures, we can avoid exhaustively scanning all {256} codewords.
Instead, we directly identify the nearest root within each type, and select the {closest of the three} as the final result.

{For Type-I {and Type-III} roots, the nearest root is obtained by selecting the coordinates with the {largest two and one absolute values, respectively}, as the nonzero entries, {assigning them magnitudes of $1$ and $\sqrt{2}$, respectively}, inheriting their signs from the original subvector, and setting the remaining coordinates to zero.}
For example, the nearest Type-I {and Type-III roots} of $(9,-8,1,-4,-2,6,5,4)$ {are} $(1,-1,0,0,0,0,0,0)$ {and $(\sqrt{2},0,0,0,0,0,0,0)$, respectively.}

For Type-II roots, the nearest root is obtained by first mapping each coordinate to $+\frac{1}{2}$ or $-\frac{1}{2}$ following its sign.
If the resulting vector contains an even number of negative coordinates, it is already a valid root.
Otherwise, the sign of the coordinate with the smallest absolute value is flipped.
For example, the initial sign mapping of $(9,-8,1,-4,-2,6,5,4)$ gives
$\left(\frac{1}{2},-\frac{1}{2},\frac{1}{2},-\frac{1}{2},-\frac{1}{2},\frac{1}{2},\frac{1}{2},\frac{1}{2}\right)$,
which contains three negative coordinates.
Since the third coordinate has the smallest absolute value, its sign is flipped, resulting in
$\left(\frac{1}{2},-\frac{1}{2},-\frac{1}{2},-\frac{1}{2},-\frac{1}{2},\frac{1}{2},\frac{1}{2},\frac{1}{2}\right)$, which is a valid root.

After the nearest root is identified, \ourMethod maps it to the unique 8-bit codeword index via a fast precomputed root-to-index mapping (e.g., a hash-based mapping). 
Only this index is stored rather than the 8D codeword itself. 
Therefore, each 8D subvector is compressed into a single 8-bit code, corresponding to an average of 1 bpd.


\subsection{Quantization Quality Analysis}
\label{sec:quantization-analysis}
This section analyzes the quantization quality of \ourMethod theoretically in individual 8D subspaces and the full-dimensional space, and further evaluates its near-optimality at both local and global scales.

We define quantization similarity to measure how well the quantized representation preserves the direction of the original vector. Specifically, for a normalized vector $\mathbf{o}$, it is defined as the inner product between $\mathbf{o}$ and its unit-norm quantized representation $\mathcal{Q}_{E8}(\mathbf{o})$, i.e., $\langle\mathbf{o},\mathcal{Q}_{E8}(\mathbf{o})\rangle$, which lies in $[-1,1]$. A value closer to $1$ indicates closer directional alignment and thus higher quantization quality.

\noindent
\textbf{Quantization Similarity in 8D Space.}
We first develop an intuitive understanding of why \ourMethod achieves high quantization similarity in 8D space from the perspectives of both codeword allocation and sphere-packing geometry. We then theoretically derive its expected quantization similarity.

Quantization similarity reflects the distance between a unit input vector and its assigned codeword on the unit sphere. 
Recall that \ourMethod uses an $E_8$-lattice-based codebook, while RaBitQ adopts a hypercube-vertex codebook.
Although both codebooks are globally symmetric and balanced with comparable size, their local angular arrangements differ substantially. 
The hypercube-vertex codebook enumerates all sign patterns, so many neighboring codewords differ in only one sign and represent highly similar directions. This substantial angular redundancy allocates multiple codewords to the same local regions of the unit sphere, consequently leaving other directions poorly covered. 
The $E_8$ codebook instead combines {three} complementary codeword types. Its coordinate-dense Type-II roots form the even-parity half of the hypercube vertices, reducing overlap among nearby codewords, while its coordinate-sparse Type-I {and Type-III} roots fill the coverage gaps left by the Type-II roots.

This reduced angular redundancy can also be understood from the geometric origin of the codebook: the $E_8$ lattice achieves the densest sphere packing in 8D space. In this packing, 240 surrounding spheres touch a central unit sphere without overlapping, and the touch points exactly correspond to the {Type-I and Type-II} codewords. This non-overlap keeps these codewords well separated on the unit sphere and reduces angular redundancy. As illustrated in Figure~\ref{fig:intro-compare}, lattice-inspired codewords exhibit less coverage redundancy and leave smaller poorly covered regions than cube-vertex codewords, keeping input unit vectors closer to their nearest codewords.

Theorem~\ref{theo:0.85}\footnote{The proofs of Theorems~\ref{theo:0.85}, \ref{theo:high-dimensional-similarity}, \ref{theo:optimality}, and \ref{theo:block-balance} are provided in the technical report~\cite{technique-report}.} quantifies this geometric advantage by characterizing the expected quantization similarity in the 8D subspace, showing that it is around ${0.8511}$, reaching {99.49}\% of the optimum in the 8D subspace (detailed later).

\begin{theorem}[Expected Quantization Similarity in 8D Space]
\label{theo:0.85}
Let
$
\mathbf{u}^{(i)}
=
\tilde{\mathbf{o}}^{(i)}/\|\tilde{\mathbf{o}}^{(i)}\|
$
denote the unit direction of $\tilde{\mathbf{o}}^{(i)}$, and let
$\bar{\mathbf{o}}^{(i)}$ be its quantized codeword produced by \ourMethod. Then,
\begingroup
\small
\begin{equation*}
{
\mathbb{E}
\left[
\left\langle
\mathbf{u}^{(i)},
\bar{\mathbf{o}}^{(i)}
\right\rangle
\right]
\approx {0.8511}.
}
\end{equation*}
\endgroup
\end{theorem}


\noindent
\textbf{Quantization Similarity in the Full-Dimensional Space.}
We next extend the above analysis from individual 8D subspaces to the full-dimensional space. {Recall that \ourMethod first normalizes and randomly rotates the original vector in the full-dimensional space, and then partitions the rotated vector into 8D blocks for quantization.} Since these blocks generally have different norms, their contributions to the overall similarity are non-uniform. As a result, the full-dimensional quantization similarity is governed by a norm-weighted aggregation of the block-level similarities, rather than simply inheriting the expected 8D similarity of ${0.8511}$. To theoretically characterize this effect, we derive Theorem~\ref{theo:high-dimensional-similarity}, showing that the expected full-dimensional quantization similarity converges to approximately ${0.8250}$ as the dimensionality increases. This value exceeds $0.798$, the expected quantization similarity theoretically established for RaBitQ~\cite{RaBitQ}, suggesting that \ourMethod preserves the original vector geometry more accurately after quantization.

\begin{theorem}
[Expected Quantization Similarity in High-Dimensional Spaces]
\label{theo:high-dimensional-similarity}
For a normalized vector $\mathbf{o} \in \mathbb{R}^{d}$, the expected quantization similarity of \ourMethod is
\begingroup
\small
{
\[
\mathbb{E}\!\left[
\left\langle
\mathbf{o},
\mathcal{Q}_{E8}(\mathbf{o})
\right\rangle
\right]
\approx
{0.8511}
\sqrt{\frac{d}{8}}
\frac{
\Gamma\!\left(\frac{9}{2}\right)
\Gamma\!\left(\frac{d}{2}\right)
}{
\Gamma(4)
\Gamma\!\left(\frac{d+1}{2}\right)
}.
\]}
\endgroup
{
For $d \in [64,+\infty)$, the expected similarity lies in
$({0.8250},{0.8282}]$ and converges to approximately ${0.8250}$ as
$d\rightarrow\infty$.
}
\end{theorem}

To eliminate this similarity loss caused by different norms, a natural approach is to independently normalize and randomly rotate each 8D block before quantization. In this way, every block is quantized as a unit vector, allowing the 8D quantization similarity of ${0.8511}$ to be directly preserved in the full-dimensional representation. However, this approach requires storing the norm of each 8D block separately to recover the full-dimensional distance.
Assuming a 32-bit floating-point norm per block, this incurs an additional storage overhead of $32/8=4$ bpd, which is substantially larger than the quantized representation itself and undermines the goal of vector quantization.
Therefore, \ourMethod instead normalizes the full-dimensional vector as a whole, trading a slight loss in quantization similarity for substantially lower storage overhead.

\begin{figure}[t]
    \centering
    \includegraphics[width=\linewidth]{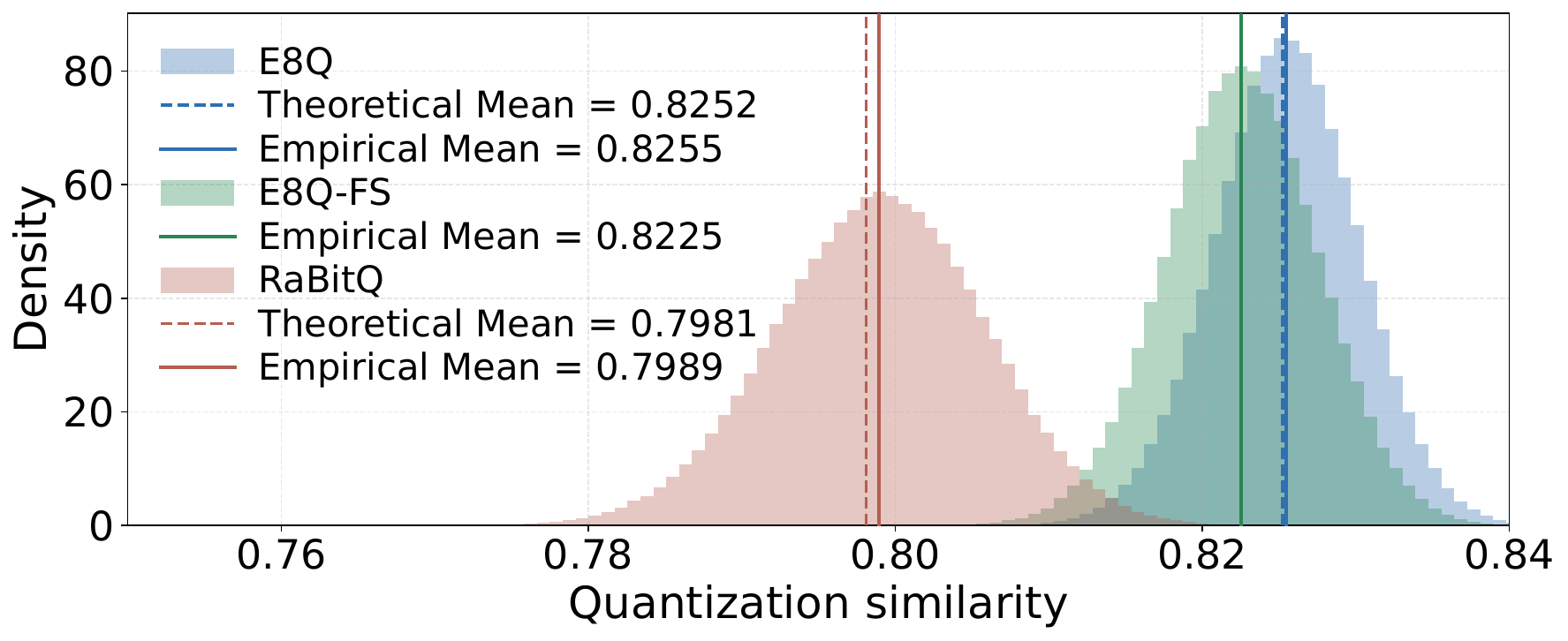}
    \vspace{-0.3in}
    \caption{Full-dimensional quantization similarity comparison of \ourMethod, \ourFS and \rabitq ($d=960$).}
    \vspace{-0.1in}
    \label{fig:quantization-similarity-distribution}
\end{figure}

Figure~\ref{fig:quantization-similarity-distribution} compares the empirical distributions of full-dimensional quantization similarity for RaBitQ and \ourMethod. The empirical similarity values of \ourMethod concentrate around ${0.8255}$, closely matching the theoretical value of ${0.8252}$ when $d=960$ and thereby validating our theoretical analysis. Compared with RaBitQ, \ourMethod achieves not only a higher expected similarity but also a tighter distribution around the mean, indicating a smaller variance in full-dimensional quantization similarity.

\noindent
\textbf{Optimality Analysis.}
Prior works characterize quantization optimality primarily through asymptotic scaling laws or rate--distortion bounds~\cite{RaBitQ,turboquant,jhq}, but do not explicitly quantify how closely a given quantizer approaches the theoretical optimum. Theorem~\ref{theo:optimality} addresses this by deriving explicit approximation ratios for \ourMethod at two scales: globally, relative to the optimal $d$-dimensional directional quantizer under a $d$-bit budget, and locally, relative to the optimal 8D directional quantizer under an 8-bit budget.

\begin{theorem}[Global and Local Near-Optimality of \ourMethod]
\label{theo:optimality}
For a normalized vector $\mathbf{o}\in\mathbb{R}^{d}$, let
$\mathcal{Q}_{d}^{*}$ denote the globally optimal $d$-dimensional
$d$-bit directional quantizer. Its expected quantization similarity is
upper bounded by
$\mathbb{E}\!\left[
\left\langle
\mathbf{o},
\mathcal{Q}_{d}^{*}(\mathbf{o})
\right\rangle
\right]
\leq
\frac{\sqrt{3}}{2}.$
Accordingly, the expected quantization similarity of \ourMethod relative
to the global optimum satisfies
\begingroup
\small
\begin{equation*}
\frac{
\mathbb{E}\!\left[
\left\langle
\mathbf{o},
\mathcal{Q}_{E8}(\mathbf{o})
\right\rangle
\right]
}{
\mathbb{E}\!\left[
\left\langle
\mathbf{o},
\mathcal{Q}_{d}^{*}(\mathbf{o})
\right\rangle
\right]
}
\geq
\frac{{0.8250}}{\sqrt{3}/2}
\approx
{95.26}\%.
\end{equation*}
\endgroup
Applying the same optimality analysis to each native 8D quantization unit yields the local optimum, which is upper bounded by $0.85551$. Since \ourMethod achieves ${0.8511}$ in each 8D subspace (Theorem~\ref{theo:0.85}), it attains at least ${99.49}\%$ of the local optimum.
\end{theorem}


Notably, the ${99.49}\%$ local approximation ratio shows that the native 8D quantizer of \ourMethod approaches the theoretical local optimum extremely closely, while the ${95.26}\%$ global approximation ratio demonstrates that this high degree of optimality is largely preserved after aggregating the 8D quantization results in the full-dimensional space.

\begin{figure*}[!t]
    \centering
    \captionsetup{skip=2pt}
    \includegraphics[width=\linewidth]{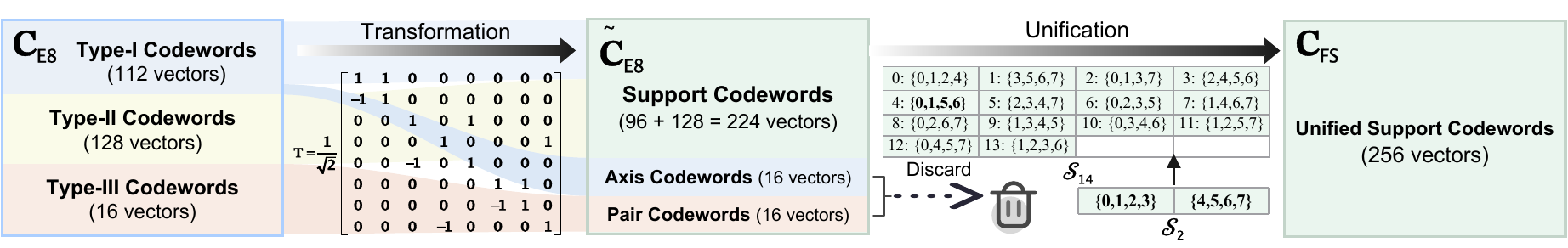}
    \caption{{Codeword unification from \(\mathbf{C}_{\mathrm{E8}}\) to \(\mathbf{C}_{\mathrm{FS}}\).}}
    \label{fig:codeword-unification}
    \Description{The transformation yields 224 support codewords, 16 axis codewords,
    and 16 pair codewords. Two new supports replace the axis and pair codewords.
    In the bottom-right quadrant, the added supports occupy the cells where the
    two pair bits are both zero or both one.}
\end{figure*}

\subsection{Distance Estimator}
\label{sec:distance-estimator}

This section describes how \ourMethod-quantized vectors are used for distance estimation during query processing, and analyzes the estimation error. \ourMethod similarly decomposes the squared Euclidean distance according to Equation~\ref{eq:distance-decomposition}, and distance estimation reduces to estimating the inner product $\mathrm{IP}=\langle\mathbf{o},\mathbf{q}\rangle$. Let $\widehat{\mathrm{IP}}$ denote its estimate. {Following RaBitQ~\cite{RaBitQ}, \ourMethod employs the distance estimator:}
\begingroup
\small
\begin{equation}
\label{eq:ip-estimator}
\widehat{\mathrm{IP}}
=
\frac{
\left\langle
\mathbf{q},
\mathcal{Q}_{E8}(\mathbf{o})
\right\rangle
}{
\left\langle
\mathbf{o},
\mathcal{Q}_{E8}(\mathbf{o})
\right\rangle
}.
\end{equation}
\endgroup

At query time, we normalize the query $\mathbf{q}_r$ in the same way as the data vector to obtain $\mathbf{q}$, apply the same padding and rotation to obtain $\mathbf{q}'=P^{-1}\mathbf{q}$, and partition $\mathbf{q}'$ into the 8D blocks, with the $i$-th subvector denoted by $\mathbf{q}'^{(i)}$. By the orthogonality of $P$, the numerator in Equation~\ref{eq:ip-estimator} can then be computed as
\begingroup
\small
\begin{equation}
\label{eq:e8q-lut-estimation}
\left\langle
\mathbf{q},
\mathcal{Q}_{E8}(\mathbf{o})
\right\rangle
=
\frac{1}{\sqrt{L}}
\sum_{i=0}^{L-1}
\left\langle
\mathbf{q}'^{(i)},
\bar{\mathbf{o}}^{(i)}
\right\rangle
=
\frac{1}{\sqrt{L}}
\sum_{i=0}^{L-1}
\mathrm{LUT}^{(i)}
\left[
\mathrm{id}^{(i)}
\right].
\end{equation}
\endgroup
Here, $\mathrm{LUT}^{(i)}$ denotes a lookup table in the $i$-th subspace. For each $\mathbf{q}'^{(i)}$, $\mathrm{LUT}^{(i)}$ stores the inner products between $\mathbf{q}'^{(i)}$ and all codewords in $\mathcal{C}_{E_8}$, while $\mathrm{id}^{(i)}$ denotes the stored 8-bit code of $\bar{\mathbf{o}}^{(i)}$. Therefore, the numerator in Equation~\ref{eq:ip-estimator} is obtained through one LUT lookup per 8D subvector followed by accumulation, while the denominator can be precomputed during index construction.

{This estimator remains unbiased because \ourMethod preserves the estimation formulation and randomization scheme of RaBitQ, changing only the codebook used to generate the quantized representation. The error analysis of RaBitQ therefore also applies to \ourMethod.}
Let
$\alpha_{E8Q}
=
\langle\mathbf{o},\mathcal{Q}_{E8}(\mathbf{o})\rangle$
denote the quantization similarity of \ourMethod, then
\begingroup
\small
\[
|\widehat{\mathrm{IP}}-\mathrm{IP}|
\leq
\frac{\sqrt{1-\alpha_{E8Q}^2}}{\alpha_{E8Q}}
\cdot
\frac{\epsilon_0}{\sqrt{d-1}},
\quad
\text{w.p. } \geq 1-2e^{-\epsilon_0^2/2},
\]
\endgroup
where $\epsilon_0$ controls the confidence level. {Theorem~\ref{theo:error-radius} further shows that the higher quantization similarity of \ourMethod leads to a tighter confidence radius than RaBitQ.}

\begin{theorem}[Tighter Confidence Radius of \ourMethod]
\label{theo:error-radius}
Let $\varepsilon(\alpha_{E8Q})$ and $\varepsilon(\alpha_{RaBitQ})$ denote the confidence radii of \ourMethod and RaBitQ, respectively, under the same dimensionality $d$ and confidence parameter $\epsilon_0$. Then, their ratio is
\begingroup
\small
\begin{equation*}
\frac{
\varepsilon(\alpha_{E8Q})
}{
\varepsilon(\alpha_{RaBitQ})
}
=
\frac{
\sqrt{1-\alpha_{E8Q}^{2}}/\alpha_{E8Q}
}{
\sqrt{1-\alpha_{RaBitQ}^{2}}/\alpha_{RaBitQ}
}
\approx {0.9067}.
\end{equation*}
\endgroup
Therefore, \ourMethod achieves an approximately ${9.33}\%$ smaller confidence radius than RaBitQ.
\end{theorem}

\begin{proof}
We omit this proof, as it is straightforward.
\end{proof}

The smaller confidence radius of \ourMethod implies a narrower interval around the estimated inner product, leading to a more precise approximation of the true distance. Moreover, existing methods~\cite{RaBitQ,RaBitQ2,trim,DCO} derive distance lower bounds from such confidence intervals for vector pruning. If the lower bound of a vector already exceeds the current $k$-th smallest distance, the more expensive distance computation can be safely skipped. By providing a smaller confidence radius, \ourMethod yields a tighter distance lower bound and thus enables more effective vector pruning.

\section{\ourMethod with FastScan Acceleration}
\label{sec:fastscan}
During vector search, FastScan~\cite{FastScan1,FastScan2} accelerates LUT-based distance estimation by storing small LUTs in SIMD registers, reducing memory accesses and enabling parallel lookups.
However, since \ourMethod uses a 256-codeword codebook,
direct LUT-based distance estimation requires a 256-entry LUT
for each 8D block.
Typically with 8 bits per entry, the LUT occupies 256 bytes,
far exceeding the typical SIMD register capacity of 16--64 bytes.
Furthermore, the three codeword types exhibit distinct coordinate
patterns, making it difficult to decompose their inner products
into smaller LUTs using a common indexing scheme.

To overcome these limitations and enable efficient FastScan
across various SIMD architectures, we introduce \ourFS, a variant of
\ourMethod based on \emph{codeword unification and code decomposition}.
First, \ourFS transforms the original codebook into a unified, symmetric representation
(Section~\ref{sec:fastscan-codebook}).
{
Then, it exploits structural symmetries at different levels
to construct three code layouts, each decomposing the original
256-entry LUT into two LUTs with 64, 32, or 16 entries (Section~\ref{sec:fastscan-estimation}).
These designs preserve the quantization advantages
of \ourMethod while enabling efficient distance estimation
across SIMD instruction sets, including x86 AVX2 and AVX512, and ARM NEON.}

\vspace{-0.1in}
\subsection{Codeword Unification and Determination}
\label{sec:fastscan-codebook}
\noindent
\textbf{Codeword Unification.}
The original \ourMethod codebook contains three types of codewords
with different numbers of nonzero coordinates, complicating unified
encoding. To facilitate codeword unification, we first apply an
orthogonal transformation that reorganizes their coordinate patterns
while preserving lengths and pairwise angles.
Specifically, we pair the eight coordinates as
$(0,1)$, $(2,4)$, $(3,7)$, and $(5,6)$, and transform each pair by
$
(x_i,x_j)
\mapsto
\left(
\frac{x_i+x_j}{\sqrt{2}},
\frac{x_j-x_i}{\sqrt{2}}
\right).
$
These transformations define the orthogonal
matrix $\mathbf{T}$ shown in Figure~\ref{fig:codeword-unification}.

Under this transformation, the original 256 codewords are
reorganized into three types: 224 support codewords,
16 axis codewords, and 16 pair codewords, as detailed below.

\begin{itemize} [leftmargin=*,topsep=2pt,itemsep=2pt,parsep=0pt]
\item
\textbf{Support codewords (224 vectors):}
Each support codeword has exactly four nonzero coordinates, each taking a value of either $+1/2$ or $-1/2$. For a codeword
$\mathbf{r}=(r_0,\ldots,r_7)\in\mathbb{R}^{8}$, we define its support as the set of indices of its nonzero coordinates, i.e.,
$
\operatorname{sup}(\mathbf{r})
=
\{i\in\{0,\ldots,7\}\mid r_i\neq0\}.
$
The support codewords admit 14 possible supports, collected in the set $\mathscr{S}_{14}$ shown in Figure~\ref{fig:codeword-unification}. For each support in $\mathscr{S}_{14}$, all $2^4=16$ sign patterns occur, yielding $14\times16=224$ codewords in total. Formally,
\begingroup
\small
\begin{equation*}
\widetilde{\mathcal{R}}_{\mathrm{S}}
=
\left\{
\mathbf{r}\in
\left\{0,\pm\frac{1}{2}\right\}^{8}
\;\middle|\;
\operatorname{sup}(\mathbf{r})\in\mathscr{S}_{14}
\right\},
\qquad
\left|\widetilde{\mathcal{R}}_{\mathrm{S}}\right|
=
224.
\label{eq:e8-support-roots}
\end{equation*}
\endgroup

\item
\textbf{Axis codewords (16 vectors):}
Each axis codeword has exactly one nonzero coordinate with value $\pm1$. Formally,
\begingroup
\small
\begin{equation*}
\widetilde{\mathcal{R}}_{\mathrm{A}}
=
\left\{
\pm\mathbf{e}_i
\mid
i\in\{0,\ldots,7\}
\right\},
\qquad
\left|\widetilde{\mathcal{R}}_{\mathrm{A}}\right|
=
16.
\label{eq:e8-axis-roots}
\end{equation*}
\endgroup
\item
\textbf{Pair codewords (16 vectors):}
Each pair codeword has two nonzero coordinates in the same coordinate pair, with values independently chosen from $\{-1/\sqrt{2},+1/\sqrt{2}\}$. Formally,
{
\begingroup
\small
\begin{equation*}
\widetilde{\mathcal{R}}_{\mathrm{P}}
=
\left\{
\frac{\pm\mathbf{e}_i\pm\mathbf{e}_j}{\sqrt{2}}
\;\middle|\;
(i,j)\in\{(0,1),(2,4),(3,7),(5,6)\}
\right\},
\qquad
\left|\widetilde{\mathcal{R}}_{\mathrm{P}}\right|=16.
\end{equation*}
\endgroup
}
\end{itemize}

Taking the union of these three types yields the transformed codebook
$\widetilde{\mathbf{C}}_{\mathrm{E8}}=\widetilde{\mathcal{R}}_{\mathrm{S}}\cup\widetilde{\mathcal{R}}_{\mathrm{A}}\cup\widetilde{\mathcal{R}}_{\mathrm{P}}$.
We observe that 224 of the 256 transformed codewords are support codewords, accounting for the vast majority.
We therefore discard the remaining 32 codewords and introduce two complementary supports $\mathscr{S}_{2}$ to obtain a fully unified support-based codewords.
Each new support contributes 16 sign patterns, replacing the 32 discarded codewords.
As shown in Figure~\ref{fig:codeword-unification}, combining them with the original support set $\mathscr{S}_{14}$ gives
$\mathscr{S}_{16}=\mathscr{S}_{14}\cup\mathscr{S}_{2}$, which yields the codebook of \ourFS:
\begingroup
\small
\begin{equation*}
\mathbf{C}_{\mathrm{FS}}
=
\left\{
\mathbf{c}
\in
\left\{
0,\pm\frac{1}{2}
\right\}^{8}
\;\middle|\;
\operatorname{sup}(\mathbf{c})
\in
\mathscr{S}_{16}
\right\},
\qquad
\left|
\mathbf{C}_{\mathrm{FS}}
\right|
=
256.
\label{eq:fastscan-codebook}
\end{equation*}
\endgroup

Since $\mathbf{T}$ is orthogonal, $\widetilde{\mathbf{C}}_{\mathrm{E8}}$
retains the geometry and quantization quality of $\mathbf{C}_{\mathrm{E8}}$.
We construct $\mathbf{C}_{\mathrm{FS}}$ from
$\widetilde{\mathbf{C}}_{\mathrm{E8}}$ by removing the axis and pair
codewords and adding codewords supported on $\mathscr{S}_2$
to compensate for the resulting loss in directional coverage.
As shown in Figure~\ref{fig:quantization-similarity-distribution}, $\mathbf{C}_{\mathrm{FS}}$ achieves nearly identical quantization similarity to $\mathbf{C}_{\mathrm{E8}}$ (0.8225 vs.~0.8255), confirming that $\mathbf{C}_{\mathrm{FS}}$ provides unified
codewords with negligible loss in quantization quality.



\noindent
\textbf{Codeword Determination.}
Given $\tilde{\mathbf{o}}^{(i)}$, we find its nearest codeword by
$
\bar{\mathbf{o}}^{(i)}
=
\arg\max_{\mathbf{c}\in\mathbf{C}_{\mathrm{FS}}}
\langle\tilde{\mathbf{o}}^{(i)},\mathbf{c}\rangle.
$
Rather than exhaustively evaluating all 256 codewords,
we only need to select a support and determine its signs.
Since every codeword has four nonzero coordinates of magnitude $1/2$
and all sign patterns are available, we select the support with
the largest sum of absolute coordinate values, then match
the signs of the corresponding coordinates.
To simplify support selection, we exploit the eight complementary
pairs in $\mathscr{S}_{16}$.
For each pair $(S,S^c)$, we compute only
$
A(S)=\sum_{j\in S}|\tilde{o}_j^{(i)}|
$
and obtain the other score as
$
A(S^c)=\|\tilde{\mathbf{o}}^{(i)}\|_1-A(S).
$
We then select the support with the highest score.
For example, let
$\tilde{\mathbf{o}}^{(i)}=(3,-2,1,-1,0,2,-2,1)$.
The support $S=\{0,1,5,6\}$ scores $9$, while its complement
scores $12-9=3$.
Here, $S$ contains the four largest absolute coordinates and
therefore has the highest score.
Matching their signs gives
$
\bar{\mathbf{o}}^{(i)}
=\frac12(1,-1,0,0,0,1,-1,0).
$



\begin{figure*}[t]
    \centering
    \captionsetup{skip=2pt}
    \includegraphics[width=\linewidth]{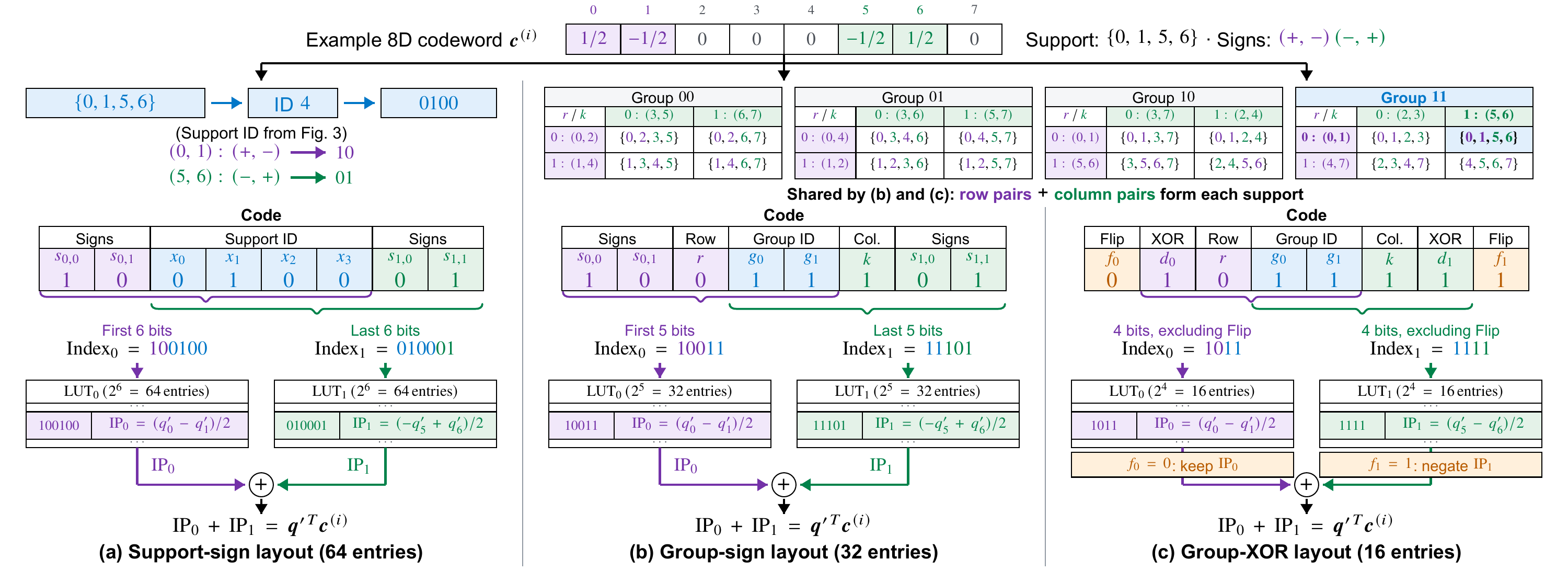}
    \caption{{Three FastScan code designs for different LUT size.}}
    \label{fig:fastscan}
    \vspace{-0.09in}
\end{figure*}

\subsection[Code Decomposition for FastScan]{%
  {Code Decomposition for FastScan}}
\label{sec:fastscan-estimation}
After identifying the nearest codeword, we next encode it to enable efficient FastScan.
The key idea is to exploit the symmetric structure of
$\mathbf{C}_{\mathrm{FS}}$ to reduce the LUT size through \emph{code
decomposition}. To accommodate different SIMD lookup capabilities,
we design three code layouts that progressively exploit more
structural symmetry to obtain smaller LUTs, as illustrated in Figure~\ref{fig:fastscan} and detailed below.

\noindent\textbf{Support--Sign Layout (64 Entries).}
Recall that each codeword has four nonzero coordinates of value
$1/2$, with their positions specified by one of 16 supports.
This layout encodes the support and signs separately, splitting
the codeword into two coordinate pairs so that its inner product
can be computed with two smaller LUTs.
Specifically, we first order the nonzero coordinates by index
and assign the first two to pair~0 and the last two to pair~1.
Second, we encode the support ID using four bits $x_0x_1x_2x_3$
and the signs of pair~$j$ using two bits $s_{j,0}s_{j,1}$,
with $1$ for positive and $0$ for negative.
We place the shared support ID between the two sign fields,
allowing both LUT indices to be extracted with simple shifts
and masks for SIMD lookups.
Finally, we use the first six bits to index $\mathrm{LUT}_0$
and the last six bits to index $\mathrm{LUT}_1$, then add the
retrieved contributions to obtain the final inner product.
Each LUT covers 16 supports and four sign patterns,
giving $16\times4=64$ entries.

For example, given the codeword $\mathbf{c}^{(i)}=\frac12(1,-1,0,0,0,-1,1,0)$, its support $\{0,1,5,6\}$ has ID~4 (i.e., $0100$), as listed in
Figure~\ref{fig:codeword-unification}.
Pairs $(0,1)$ and $(5,6)$ have signs $(+,-)$ and $(-,+)$,
encoded as $10$ and $01$, resulting in the code
$10\,|\,0100\,|\,01$.
The two lookup indices are therefore $100100$ and $010001$, retrieving from $\mathrm{LUT}_0$ and $\mathrm{LUT}_1$, respectively.
On x86 AVX-512, each 64-byte LUT fits in one 512-bit register,
enabling 64 parallel lookups with one \texttt{VPERMB} instruction.

\begingroup
\noindent\textbf{Group--Sign Layout (32 Entries).}
Recall that a support ID identifies all four nonzero coordinates,
whereas each LUT stores the inner-product contribution of only
two of them.
This layout exploits this redundancy by identifying each pair
using a group ID and one row or column bit, rather than the full
support ID.
Specifically, we first arrange the 16 supports into four groups,
shown as $2\times2$ grids in Figure~\ref{fig:fastscan}.
Each row specifies pair~0 and each column specifies pair~1,
whose union gives the support in the corresponding cell.
Second, we encode each support using a two-bit group ID $g_0g_1$,
a row bit $r$, and a column bit $k$, keeping the two sign bits per pair.
Finally, we use the first five bits to index $\mathrm{LUT}_0$
and the last five bits to index $\mathrm{LUT}_1$, then add the
retrieved items to obtain the final inner product.
Each LUT covers four groups, two row or column choices, and
four sign patterns, giving $4\times2\times4=32$ entries.

For example, given the same codeword in Figure~\ref{fig:fastscan}(b), group $11$, row $r=0$, and column $k=1$ select pairs $(0,1)$ and $(5,6)$.
Together with their sign bits $10$ and $01$, this gives the code
$10\,|\,0\,|\,11\,|\,1\,|\,01$.
The two lookup indices are therefore $10011$ and $11101$,
retrieving from $\mathrm{LUT}_0$ and $\mathrm{LUT}_1$, respectively.
On ARM NEON, each 32-byte LUT can occupy two consecutive 128-bit
registers, enabling parallel lookups with one \texttt{TBL} instruction.

\noindent\textbf{Group--XOR Layout (16 Entries).}
This layout retains the group and row/column encoding but stores
only two sign patterns per pair, using a flip bit to recover their negatives.
Specifically, we first replace each two-bit sign field with an XOR
bit $d_j$ and a flip bit $f_j$.
The XOR bit distinguishes equal signs ($0$) from opposite signs ($1$),
selecting the stored pattern $(+,+)$ or $(+,-)$, respectively.
The flip bit is $1$ when the first coordinate is negative and $0$ otherwise.
Then, we extract two four-bit indices, each containing the group
ID, one row or column bit, and one XOR bit.
We retrieve the two items, negate each if its flip bit is $1$,
and add them to obtain the final inner product.
Each LUT covers four groups, two row or column choices, and
two sign patterns, giving $4\times2\times2=16$ entries.

In Figure~\ref{fig:fastscan}(c), pair~0 has
signs $(+,-)$, so $d_0=1$ and $f_0=0$.
Pair~1 has signs $(-,+)$, so $d_1=1$ and $f_1=1$.
The resulting code is $0\,|\,1\,|\,0\,|\,11\,|\,1\,|\,1\,|\,1$,
with lookup indices $1011$ and $1111$.
Both lookups select the stored $(+,-)$ contribution.
We keep the first and negate the second to recover $(-,+)$.
On x86 AVX2, replicating each 16-byte LUT in both 128-bit lanes
of a 256-bit register enables 32 parallel lookups with \texttt{VPSHUFB}.
The \texttt{VPSIGNB} instruction applies the flips.
\par
\endgroup

\noindent\textbf{FastScan Lookup.}
For each query block $\mathbf{q}'^{(i)}$, we build two byte-quantized
LUTs of coordinate-pair contributions.
For each stored vector, we extract two indices from each block's
byte, retrieve both contributions, and add them after applying
any group--XOR flips.
We accumulate across all $L$ blocks, restore the LUT scale, and
apply $1/\sqrt{L}$ (Equation~\ref{eq:e8q-lut-estimation}) to estimate
the numerator in Equation~\ref{eq:ip-estimator}.
This estimator then gives the inner product used to estimate distance.



\section{Sub-Bit Extension}
\label{sec:sub-bit extension}
Existing quantizers typically require at least 1 bpd for vector quantization~\cite{RaBitQ,SQ,turboquant}, which limits the achievable compression ratio. A common approach to reduce the bit rate is to first apply dimensionality reduction, such as PCA, and then perform quantization at 1 bit per reduced dimension.
{This strategy can bring nearly any quantizer below one bit per input dimension. However, PCA-based dimensionality reduction adds training cost, and retrieval performance can depend strongly on the size of the calibration set and how well it represents the data being searched (see the technical report~\cite{technique-report}).} PQ~\cite{pq} provides another way to achieve higher compression by assigning fewer bits to each subspace than its dimensionality. Nevertheless, it not only requires additional training but also suffers from severe quantization accuracy degradation under such aggressive compression (Section~\ref{sec:exp:lowbit}).


{In this section, we introduce a \emph{native} sub-bit extension of \ourMethod that reduces the codebook size and thus the bits required for encoding without additional training or calibration.}
A straightforward way to reduce the codebook size is to randomly remove codewords from the codebook $\mathcal{C}_{\mathrm{FS}}$. However, such reduction can disrupt codebook balance, causing
directional bias and larger quantization errors~\cite{technique-report}.
Therefore, we propose to perform codebook reduction at the granularity of carefully constructed codeword blocks rather than individual codewords.
Starting from the 256-codeword $\mathcal{C}_{\mathrm{FS}}$, we first partition the codewords into 16 symmetric blocks, each of which preserves the structural balance of the codebook (Section~\ref{sec:codeword-blocks}). Based on these blocks, we then construct sub-bit codebooks with 128, 64, 32, and 16 codewords, corresponding to 7-, 6-, 5-, and 4-bit encoding for each 8D subvector, respectively (Section~\ref{sec:sub-bit-quantization}). 

\subsection{Symmetry-Preserving Codeword Blocks}
\label{sec:codeword-blocks}
We reorganize the 256 codewords in $\mathcal{C}_{\mathrm{FS}}$ into 16 fixed-size blocks by exploiting two structural properties inherent in the codebook. We first introduce these properties and then combine them to construct the codeword blocks, which serve as the basic units for constructing sub-bit codebooks in Section~\ref{sec:sub-bit-quantization}.

\noindent 
\textbf{Codebook Properties.} The codebook $\mathcal{C}_{\mathrm{FS}}$ exhibits two structural properties, namely \emph{complementary supports} and \emph{sign-pattern parity}.

\noindent \ding{182} 
\underline{Complementary Supports.}
Recall that $\mathcal{C}_{\mathrm{FS}}$ is constructed from the 16 supports in $\mathscr{S}_{16}$, which consists of eight complementary pairs. Denoting these pairs by $(S_1,S_1^c),\ldots,(S_8,S_8^c)$, we write
\begingroup
\small
\begin{equation*}
\mathscr{S}_{16}
=
\left\{
S_1,S_1^{c},
S_2,S_2^{c},
\ldots,
S_8,S_8^{c}
\right\},
\end{equation*}
\endgroup
where each pair $(S_i,S_i^{c})$ satisfies
$S_i\cap S_i^{c}=\varnothing
$ and $S_i\cup S_i^{c}=\{0,\ldots,7\}$.

\noindent \ding{183}
\uline{Sign-Pattern Parity.}
For each support, the four nonzero coordinates independently take positive or negative signs, yielding $2^4=16$ sign patterns.
We partition them into two equal groups according to the parity of the number of negative signs:
$\mathcal{P}^{\mathrm{even}}$ contains the eight patterns with an even number of negative signs, e.g., $(+,+,-,-)$, while
$\mathcal{P}^{\mathrm{odd}}$ contains the eight patterns with an odd number of negative signs, e.g., $(-,+,+,+)$.
Thus, each support contributes eight even-parity and eight odd-parity codewords.

\noindent
\textbf{Codeword Block Construction.}
We now combine properties to construct the codeword blocks. For each complementary support pair $(S_i,S_i^c)$, we group its even- and odd-parity codewords separately, forming two 16-codeword blocks.
The eight complementary pairs then yield 16 blocks, partitioning all 256 codewords in $\mathcal{C}_{\mathrm{FS}}$.

Formally, for a codeword $\mathbf{c}$, let $\operatorname{sign}(\mathbf{c})$
denote the signs of its four nonzero coordinates, ordered by their coordinate
positions. Then, let $\mathcal{B}_i^{\mathrm{even}}$ and
$\mathcal{B}_i^{\mathrm{odd}}$ denote the two codeword blocks constructed
from the $i$-th complementary support pair $(S_i,S_i^c)$ using the
even-parity sign-pattern group $\mathcal{P}^{\mathrm{even}}$ and the
odd-parity sign-pattern group $\mathcal{P}^{\mathrm{odd}}$, respectively.
The two blocks can be written as
\begingroup
\small
\begin{equation*}
\mathcal{B}_i^{\mathrm{even}}
=
\left\{
\mathbf{c}\in\mathcal{C}_{\mathrm{FS}}
\mid
\operatorname{sup}(\mathbf{c})\in\{S_i,S_i^c\},
\;
\operatorname{sign}(\mathbf{c})\in\mathcal{P}^{\mathrm{even}}
\right\},
\end{equation*}
\endgroup
\begingroup
\small
\begin{equation*}
\mathcal{B}_i^{\mathrm{odd}}
=
\left\{
\mathbf{c}\in\mathcal{C}_{\mathrm{FS}}
\mid
\operatorname{sup}(\mathbf{c})\in\{S_i,S_i^c\},
\;
\operatorname{sign}(\mathbf{c})\in\mathcal{P}^{\mathrm{odd}}
\right\}.
\end{equation*}
\endgroup

This construction preserves strong structural balance within each block. As shown in Theorem~\ref{theo:block-balance}, the codewords in every block (corresponding to the case $m=1$) satisfy two properties: (1) their vector sum is zero, implying no directional bias. (2) their outer products sum to a scalar multiple of the identity matrix, implying uniform energy across all eight dimensions. Importantly, both properties are preserved under the union of any number of complete blocks, enabling the sub-bit codebooks described next.

\begin{theorem}[Block-Wise Balance and Compositional Preservation]
\label{theo:block-balance}
Let $\mathbf{I}_8$ denote the $8\times8$ identity matrix. For any union
$\mathcal{C}^{(m)}$ of $m$ complete codeword blocks, we have
\begingroup
\small
\begin{equation*}
\sum_{\mathbf{c}\in\mathcal{C}^{(m)}} \mathbf{c}
= \mathbf{0},
\qquad
\sum_{\mathbf{c}\in\mathcal{C}^{(m)}}
\mathbf{c}\mathbf{c}^{\top}
= 2m\mathbf{I}_8.
\end{equation*}
\endgroup
The case $m=1$ gives the block-wise balance, while larger $m$ shows that these properties are preserved under block composition.
\end{theorem}

\subsection{Block-Based Sub-Bit Quantization}
\label{sec:sub-bit-quantization}
Based on the constructed symmetry-preserving codeword blocks, we extend \ourMethod to sub-bit quantization, i.e., below 1 bpd.


\noindent
\textbf{Sub-Bit Codebook Construction.} 
Given a bit budget of $b$ bits per 8D subspace, where
$b\in\{4,5,6,7\}$, we construct a sub-bit codebook $\mathcal{C}_b$ of size $2^b$ by selecting
$n_b=2^b/16$ complete codeword blocks.
Accordingly, $\mathcal{C}_4$, $\mathcal{C}_5$, $\mathcal{C}_6$,
{and $\mathcal{C}_7$} contain 1, 2, 4 and 8 complete
blocks, corresponding to 16, 32, 64 and 128 codewords, respectively.
For each bit budget, the corresponding codebook can therefore be constructed
by combining the required number of complete blocks. One possible construction
is
\begin{equation*}
\begin{aligned}
\mathcal{C}_4
&=
\mathcal{B}_1^{\mathrm{even}},
&\qquad
\mathcal{C}_5
&=
\mathcal{B}_1^{\mathrm{even}}
\cup
\mathcal{B}_1^{\mathrm{odd}},
\\
\mathcal{C}_6
&=
\bigcup_{i=1}^{2}
\left(
\mathcal{B}_i^{\mathrm{even}}
\cup
\mathcal{B}_i^{\mathrm{odd}}
\right),
&\qquad
\mathcal{C}_7
&=
\bigcup_{i=1}^{4}
\left(
\mathcal{B}_i^{\mathrm{even}}
\cup
\mathcal{B}_i^{\mathrm{odd}}
\right).
\end{aligned}
\end{equation*}
By Theorem~\ref{theo:block-balance}, any $\mathcal{C}_b$ formed from complete blocks preserves the structural balance properties established above, thereby maintaining balanced directional coverage as the codebook size decreases. 



\noindent
\textbf{Distance Estimation.}
At query time, for each rotated query subvector, we first construct a LUT that stores its inner products with all $2^b$ codewords in $\mathcal{C}_b$, indexed by their corresponding $b$-bit codes. Then, for each data subvector, its $b$-bit code is used to directly look up the corresponding value from the LUT. The retrieved subvector-level inner products are accumulated across all subspaces and subsequently used to recover the estimated Euclidean distance following the same distance decomposition as \ourMethod. Notably, the 4-bit configuration can directly adopt the same efficient SIMD-based lookup strategy as 4-bit PQ. Specifically, $\mathcal{C}_4$ contains exactly 16 codewords, allowing each 8D subvector to be represented by a 4-bit index and evaluated using a 16-entry LUT.



\section{Experiments}
\label{sec:exp}
Our experiments are organized into five parts.
First, we compare the overall performance of \ourMethod with existing methods under the default 1 bpd setting, focusing on query efficiency, distance-estimation accuracy, cost of refinement (i.e., re-ranking selected candidates using exact distances to obtain more accurate distance ordering), {and tail latency} (Section~\ref{sec:exp:overall}).
Second, we compare FastScan methods {across CPU architectures} and {evaluate the codebook and LUT design of \ourFS} (Section~\ref{sec:exp:fastscan}).
Third, we evaluate the sub-bit extensions of \ourMethod against competing methods under different bit budgets, covering both training-based and native extensions (Section~\ref{sec:exp:lowbit}).
Fourth, we compare index overhead of \ourMethod with other methods in terms of construction time, storage overhead, {and peak memory usage during queries} (Section~\ref{sec:exp:index}).
Finally, we evaluate {disk-resident search} and scalability up to one billion vectors (Section~\ref{sec:exp:analysis}).

\subsection{Experimental Setup}
\label{sec:exp:setup}

\noindent \textbf{Datasets.}
Our evaluation covers 6 public datasets, whose statistics are listed in Table~\ref{tab:datasets}. They are picked to stress the quantizer along three axes: dimensionality grows from 128 (\sift) to 1536 (\openai), cardinality ranges from one million up to one billion, and the vectors come from both image descriptors (\sift, \deep, \tin, \gist) and text embeddings (\glove, \openai)~\cite{RaBitQ, DCOBenchmark, HNSW}. The 1B-scale version of \sift is held out for the scalability study.

\vspace{-0.1in}
\begin{table}[h]
  \centering
  \caption{Statistics of datasets.}
  \vspace{-0.15in}
  \label{tab:datasets}
  \resizebox{0.75\columnwidth}{!}{
  \begin{tabular}{c|c|c|c|c}
    \toprule
    Dataset & Dimension & \#Vectors & \#Queries & Source \\
    \hline
    \hline

    \rowcolor{e8qrow}
    \sift
    & 128
    &
    \begin{tabular}{@{}c@{}}
      1,000,000 \\
      \hline
      1,000,000,000
    \end{tabular}
    & 10,000
    & Images \\
    \hline

    \glove
    & 200
    & 1,193,514
    & 1,000
    & Texts \\
    \hline

    \rowcolor{e8qrow}
    \deep
    & 256
    & 1,000,000
    & 1,000
    & Images \\
    \hline

    \tin
    & 384
    & 5,000,000
    & 1,000
    & Images \\
    \hline

    \rowcolor{e8qrow}
    \gist
    & 960
    & 1,000,000
    & 1,000
    & Images \\
    \hline

    \openai
    & 1536
    & 1,000,000
    & 1,000
    & Texts \\
    \bottomrule
  \end{tabular}}
  \vspace{-0.1in}
\end{table}

\begin{figure*}[t]
    \centering
    \includegraphics[width=0.95\linewidth]{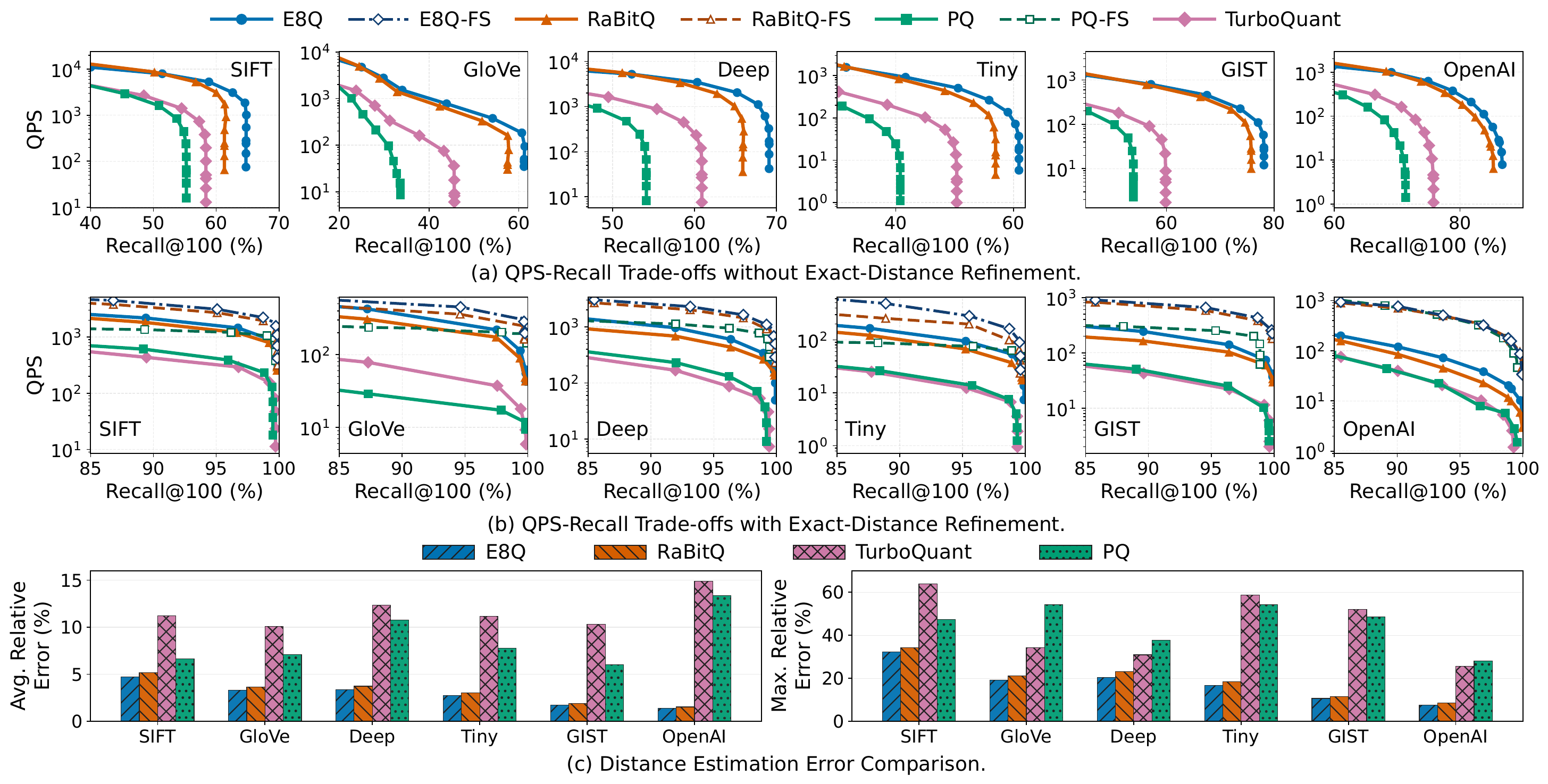}
    \vspace{-0.15in}
    \caption{Overall query performance and distance-estimation error across datasets, where relative error is defined as $\boldsymbol{|\mathrm{estimated\ dist.}-\mathrm{exact\ dist.}|/\mathrm{exact\ dist.}}$ and lower values are better.}
    \vspace{-0.1in}
    \label{fig:overall-performance}
\end{figure*}

\noindent \textbf{Compared Methods.}
Our comparison focuses on the three quantization families most widely used in practice: scalar quantization (\turboquant~\cite{turboquant}), product quantization (\pq~\cite{pq}), and directional quantization (\rabitq~\cite{RaBitQ}, \saq~\cite{SAQ}{, and \texttt{MRQ}~\cite{MRQ}}). To reflect practical usage in vector search systems, every method is integrated into the same IVF framework, where IVF narrows the search space and quantization provides compact storage and efficient distance estimation within the probed lists.
Although our evaluation mainly integrates \ourMethod into an IVF-based search framework, the quantizer itself is independent of the underlying index and can be integrated with other vector search structures (e.g., proximity graphs). 
\begin{itemize} [leftmargin=*,topsep=2pt,itemsep=2pt,parsep=0pt]
    \item \textbf{\turboquant~\cite{turboquant}.} A scalar quantizer that applies random rotation followed by per-coordinate encoding, used here at 1 bpd.
    \item \textbf{\pq~\cite{pq}.} The classical product quantizer that partitions each vector into disjoint subvectors and encodes each subvector by the ID of its nearest cluster. We use $M = d/4$ subspaces with 4-bit sub-codes, corresponding to 1 bpd.
    \item \textbf{\rabitq~\cite{RaBitQ}.} A state-of-the-art directional quantizer whose 1-bit quantization design has been introduced in Section~\ref{sec:Preliminaries}.
    \item \textbf{\saq~\cite{SAQ}.}
{
A directional quantizer that extends \rabitq by applying PCA,
allocating bits across coordinate segments according to their
variance, and quantizing each segment using code adjustment
quantization.}

\item {
\textbf{\texttt{MRQ}~\cite{MRQ}.}
A directional quantizer that applies \rabitq to the leading
PCA coordinates while accounting for the remaining coordinates
during distance estimation. Its bit rate is controlled by
the number of retained coordinates.}
\end{itemize}

\noindent \textbf{Parameter Setting.}
We fix the following default settings unless a study varies them explicitly. The IVF index uses $nlist=1024$ clusters for all methods, constructed using Faiss~\cite{meta-faiss}. All methods use the same budget of 1 bpd. \pq is configured with $M=d/4$ subspaces and 4-bit subcodes. 
{For exact-distance refinement, \ourMethod and \rabitq use distance lower bounds (Theorem~\ref{theo:error-radius}) to select candidates adaptively.
For other methods, we select the smallest tested shortlist size
that achieves 99.5\% recall on the calibration queries with
all IVF lists probed. The selected shortlist sizes are detailed in the technical report~\cite{technique-report}}. We change the number of probed clusters (i.e., $nprobe$) to draw the complete QPS--recall curves.

\noindent \textbf{Implementations.}
All methods are implemented in C++ with AVX-512 SIMD.
We use Faiss~\cite{meta-faiss} for \pq, RaBitQ-Library~\cite{RaBitQlib} for \rabitq, \texttt{turboquant\_search}~\cite{turboquantlib} for \turboquant, SAQ library~\cite{SAQlib} for \saq, {and RESQ~\cite{MRQlib} for \texttt{MRQ}}.
Experiments run on a Linux machine with 512 GB RAM and an Intel Xeon Platinum 8457C CPU, using 128 threads for index construction and one thread for querying.
{Unless otherwise specified, all experiments keep the compressed index and the full-precision vectors used for refinement in RAM.}

\subsection{Overall Performance Evaluation}
\label{sec:exp:overall}

\noindent \textbf{Query Performance.}
Figure~\ref{fig:overall-performance}(a) and Figure~\ref{fig:overall-performance}(b) report the QPS-recall trade-offs without and with refinement, respectively. Without refinement, \ourMethod reaches recall levels that none of the competing methods can attain. Specifically, compared with the strongest baseline, \rabitq, \ourMethod improves the highest achievable recall by {+3.25\%, +3.57\%, +3.12\%, +3.98\%, +2.36\%, and +1.41\%} on \sift, \glove, \deep, \tin, \gist, and \openai, respectively. At the highest pre-convergence recall attainable by the strongest baseline, E8Q improves QPS by 182.1\% on average.
With refinement enabled and FastScan disabled, \ourMethod continues to achieve the highest QPS at the same recall, outperforming the strongest baseline by 19.9\%, 36.0\%, 40.8\%, 39.3\%, 42.7\%, and 51.1\% on the six datasets, respectively, with corresponding peak QPS gains of 22.1\%, 38.3\%, 50.7\%, 52.6\%, 56.8\%, and 77.8\%.
The same trend holds for \ourFS, which achieves higher QPS than \rabitqFS over most of the displayed recall range on each dataset. The largest average QPS gain is 69.4\% on \tin. The peak QPS gains are 18.2\%, 48.7\%, 27.4\%, 94.1\%, 25.1\%, and 9.8\% on \sift, \glove, \deep, \tin, \gist, and \openai, respectively.

\noindent \textbf{Distance Estimation Errors.}
Figure~\ref{fig:overall-performance}(c) compares the \emph{average} and \emph{maximum} relative errors of distance estimation. \ourMethod consistently achieves the lowest estimation error under both metrics. Relative to \rabitq, the strongest baseline for both metrics, \ourMethod reduces the average and maximum relative errors by 9.4\% and 8.8\%, respectively, averaged over the six datasets. The lower estimation error stems from the broader directional coverage of the $E_8$-based codebook, which better preserves vector information after quantization.

\begin{figure}[ht]
    \centering
    \includegraphics[width=\linewidth]{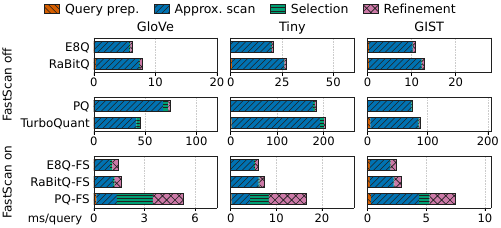}
    \vspace{-0.3in}
    \caption{Latency breakdown comparison.}
    \vspace{-0.2in}
    \label{fig:dc-comparison}
\end{figure}

\begin{figure}[ht]
    \centering
    \captionsetup{skip=5pt}
    \includegraphics[width=\linewidth]{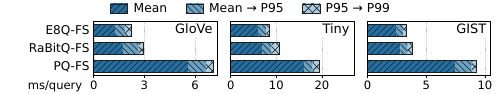}
    
    \vspace{-0.05in}
    \caption{{Tail latency comparison.}}
    \label{fig:query-latency}
    \vspace{-0.12in}
\end{figure}

\noindent {\textbf{Latency Analysis.}}
{Figure~\ref{fig:dc-comparison} breaks down the mean time per query on \glove, \tin, and \gist.
Without FastScan, approximate scanning accounts for most of the query time of both \ourMethod and \rabitq. Across the three datasets, \ourMethod spends 16.9--23.3\% less time scanning than \rabitq.
Enabling FastScan further reduces the scan time of \ourMethod by 74.4--84.1\%. Besides, \ourMethod refines fewer candidates spends 7.1--14.4\% less time on exact refinement than \rabitqFS across the three datasets.
Overall, register lookup accelerates the scan, and tighter distance bounds reduce the number of candidates requiring exact refinement. }{Figure~\ref{fig:query-latency} reports the mean, P95, and P99 query latencies. The advantage of \ourFS extends to tail latency, with reductions of 10.8--30.7\% at P95 and 13.3--25.1\% at P99 relative to \rabitqFS.}


\vspace{-0.1in}
\subsection{FastScan Design Evaluation}
\label{sec:exp:fastscan}
\begin{figure}[ht]
  \centering
  \includegraphics[width=\columnwidth]{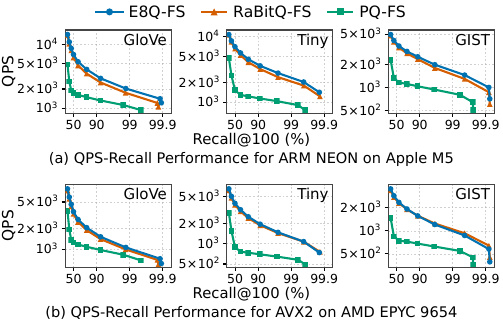}
  \vspace{-0.25in}
  \caption{{QPS-Recall Performance for \ourFS,
  \rabitqFS, and \pqFS on ARM NEON and AMD AVX2.}}
  \vspace{-0.2in}
  \label{fig:simd-qps-recall}
\end{figure}
\noindent \textbf{{FastScan across Architectures.}}
\begingroup
{Figure~\ref{fig:simd-qps-recall} compares the query performance of the three FastScan methods across two hardware platforms. \ourFS uses the 32-entry layout with ARM NEON on Apple M5 and the 16-entry layout with AVX2 on AMD EPYC 9654.}%
\endgroup\space
{On both platforms, \ourFS provides a competitive QPS-recall trade-off. On Apple M5, \ourFS achieves 18.3\%, 13.5\%, and 12.2\% higher QPS than \rabitqFS at 99.5\% recall on \glove, \tin, and \gist, respectively. On AMD EPYC, \ourFS achieves throughput comparable to \rabitqFS, with an average QPS gain of 3.6\% over the shared recall ranges across the three datasets.
These results show that \ourFS retains register-based distance estimation across architectures by adapting the LUT layout to the available shuffle instructions, demonstrating its portability across SIMD architectures.}

\begin{figure}[t]
    \centering
    \includegraphics[width=\linewidth]{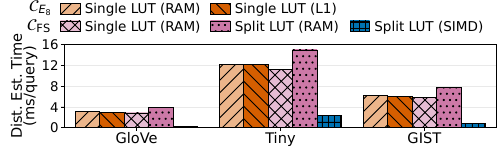}
    \vspace{-0.3in}
    \caption{{Ablation of codebook replacement, LUT splitting, and SIMD execution in FastScan.}}
    \vspace{-0.2in}
    \label{fig:t3-lookup-qps}
\end{figure}

\noindent%
{\textbf{Ablation on FastScan Design.}}\space
{Figure~\ref{fig:t3-lookup-qps} evaluates the effects of codebook replacement, LUT splitting, and SIMD execution, and to test whether keeping the LUT in L1 is enough.
$\Egt$ Single LUT (RAM) and $\Egt$ Single LUT (L1) differ by less than 2\%, because the RAM version already has a 99.71--99.94\% L1 hit rate.
$\Egt$ Single LUT (RAM) and $\mathcal{C}_{\mathrm{FS}}$ Single LUT (RAM) have similar times, showing that replacing the codebook alone does not make lookup faster.
With the codebook fixed, $\mathcal{C}_{\mathrm{FS}}$ Split LUT (RAM) is slower than $\mathcal{C}_{\mathrm{FS}}$ Single LUT (RAM) as it requires two lookups.
Finally, $\mathcal{C}_{\mathrm{FS}}$ Split LUT (SIMD) is $6.4$--$13.1\times$ faster than $\mathcal{C}_{\mathrm{FS}}$ Split LUT (RAM), showing that parallel lookup in SIMD registers more than offsets the extra lookup and cross-lane operations.}

\subsection{Evaluation on Sub-Bit Extensions}
\label{sec:exp:lowbit}
We evaluate the sub-bit (i.e., $< 1$ bpd) extensions from two perspectives.
First, for the training-based extensions, we reduce the vector dimensionality using PCA and quantize the retained coordinates at 1 bpd. {We also evaluate \ourMethod in combination with two PCA-based methods, \saq and \texttt{MRQ}. Specifically, we replace their \rabitq-based quantizers after PCA with \ourMethod and compare the resulting variants with the original methods.} For \pq, we additionally evaluate its native sub-bit quantization by varying \texttt{nbits} to match the bit budgets.
Second, for the native extensions, we compare \ourMethod with \rabitq. We extend \rabitq using the same 8-dimensional subspaces and progressively halve its codebook while preserving symmetry.

\begin{figure}[ht]
    \centering
    \vspace{-0.1in}
    \includegraphics[width=\linewidth]{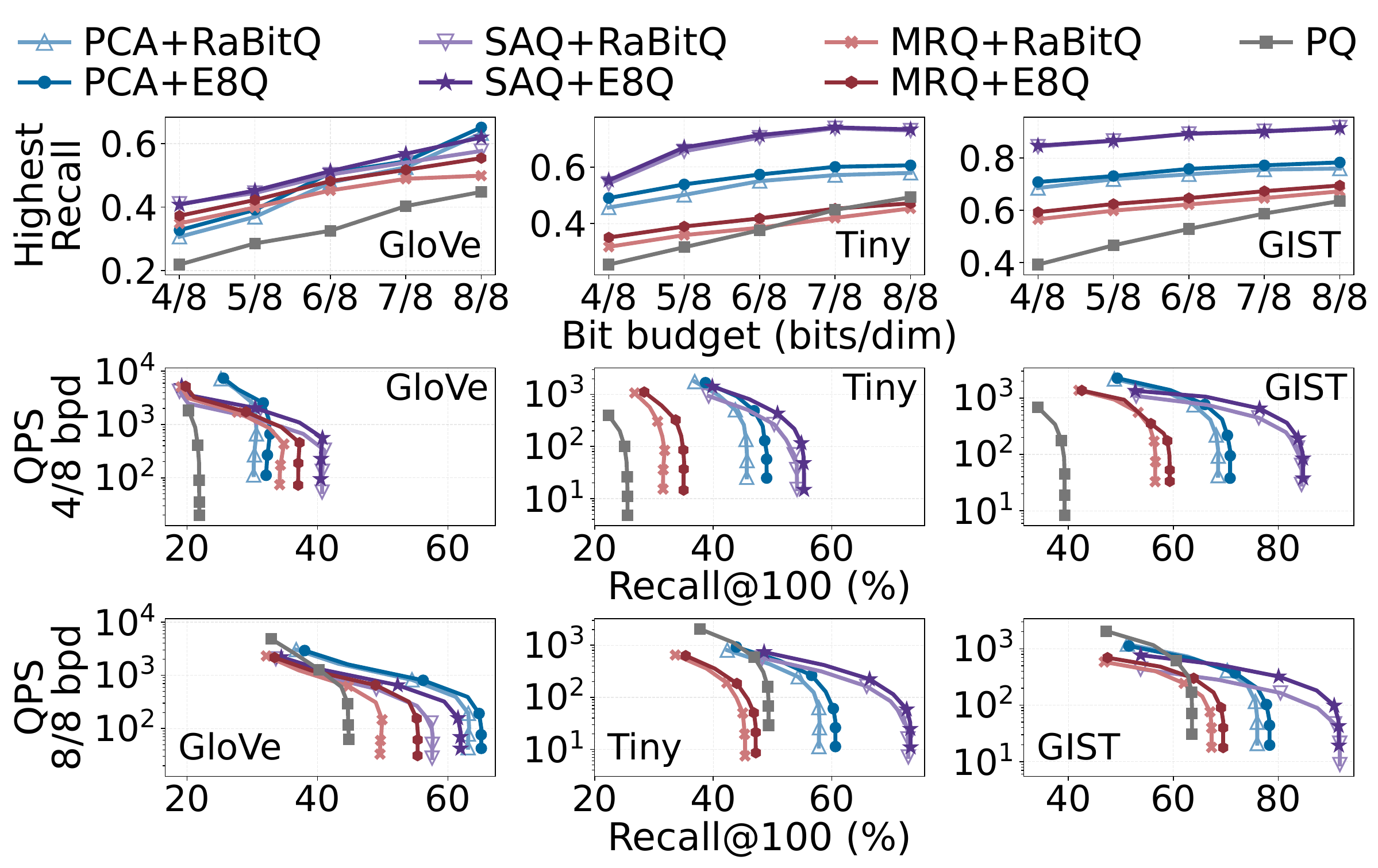}
    \vspace{-0.3in}
     \caption{{Query performance of training-based sub-bit extensions across different bit budgets.}}
    \vspace{-0.15in}
    \label{fig:pca-performance}
\end{figure}

\noindent \textbf{Training-Based Extensions.}
{
Figure~\ref{fig:pca-performance} evaluates the query performance of training-based sub-bit extensions across different bit budgets.
Across all datasets and bit budgets, either \saq+\ourMethod or PCA+\ourMethod achieves the highest or near-highest recall. Replacing the \rabitq-based quantizer with \ourMethod improves the highest achievable recall by up to +3.73\%, +4.26\%, and +5.53\% for PCA, \saq, and \texttt{MRQ}, respectively. For these three methods, the QPS gains over the shared recall ranges at 4/8 and 8/8 bits/dim average 34.2\%, 61.2\%, and 53.0\%, respectively.
These results show that PCA-based methods can provide a practical training-based extension to lower bit budgets, while the higher quantization quality of \ourMethod further preserves both accuracy and query efficiency under aggressive compression.}

\begin{figure}[ht]
    \centering

    \vspace{-0.15in}
    \includegraphics[width=\linewidth]{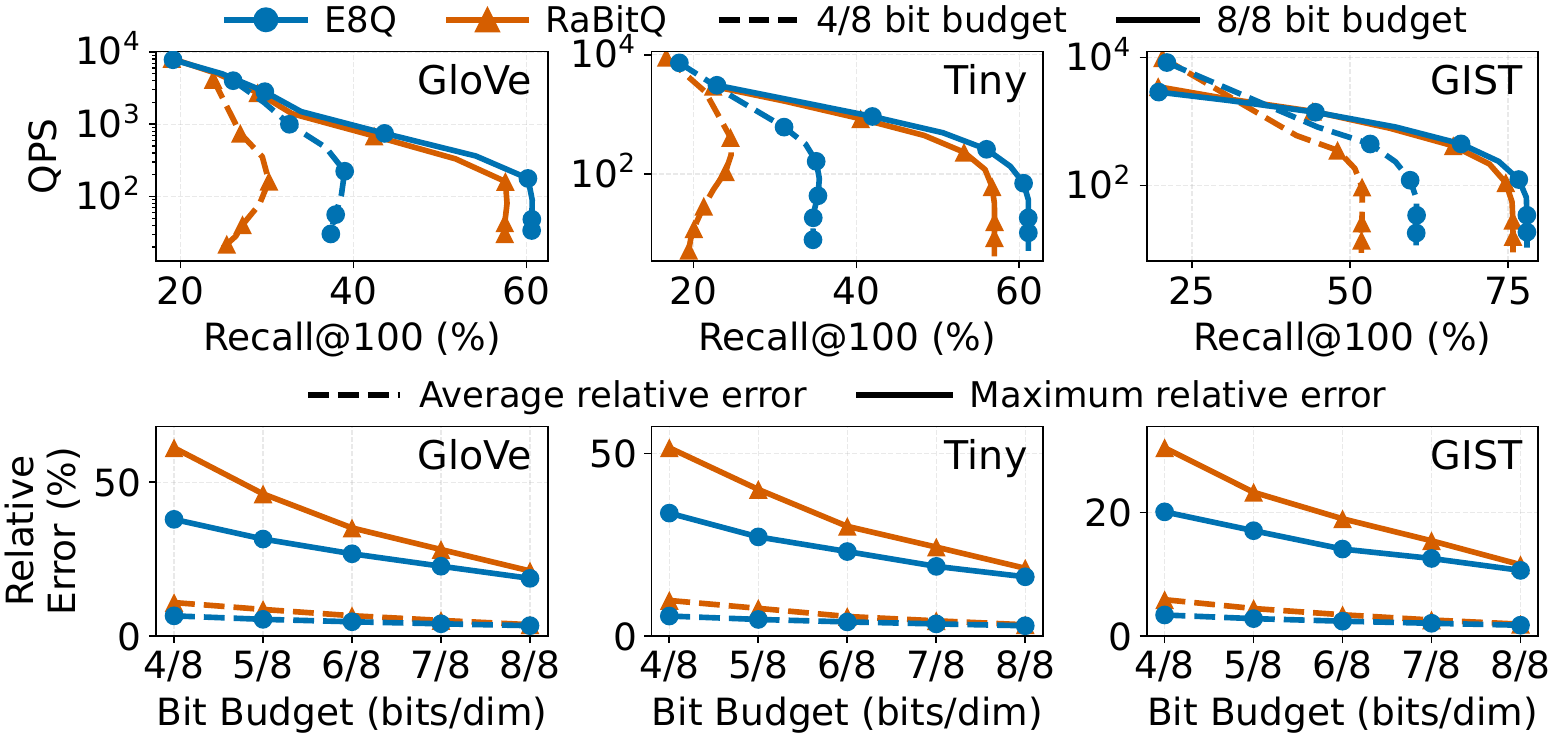}
    \vspace{-0.3in}
    \caption{Performance comparison of the native sub-bit extension between \ourMethod and \rabitq.}
    \vspace{-0.1in}
    \label{fig:lowbit-performance}
\end{figure}

\noindent
\textbf{Native Extension Comparison.}
Figure~\ref{fig:lowbit-performance} evaluates the native training free sub-bit extensions of \ourMethod and \rabitq across different bit budgets.
Compared with \rabitq at 8/8 bits/dim, \ourMethod improves the highest achievable recall by +2.91\%, +4.16\%, and +2.21\% on \glove, \tin, and \gist, respectively. At 4/8 bits/dim, these gains increase to +8.76\%, +10.83\%, and +8.58\%.
The QPS-recall results further show that \ourMethod achieves substantially higher throughput at comparable recall, particularly under lower bit budgets. A similar trend is also observed in distance estimation, where \ourMethod consistently achieves lower average and maximum relative errors. At 4/8 bits/dim, {\ourMethod reduces these errors by 42.0\% and 35.6\%, respectively, on average across the three datasets.}
These results show that the symmetry-preserving sub-bit codebook of \ourMethod retains higher quantization quality under increasingly limited bit budgets. The technical report~\cite{technique-report} further presents an ablation study that evaluates the contribution of symmetry-preserving codebook construction.



\vspace{-0.1in}
\begin{table}[ht]
\centering
\caption{Index construction time (s).}
\vspace{-0.15in}
\label{tab:build-time}
\resizebox{0.9\columnwidth}{!}{
\begin{tabular}{c|c|c|c|c|c|c|c}
\toprule
Method & Stage & \sift & \glove & \deep & \tin & \gist & \openai \\
\hline
\hline
\ourMethod & \cellcolor{buildcol}Encoding & 0.0590 & 0.148 & \textbf{0.0941} & 0.689 & 0.301 & \textbf{0.422} \\
\hline
\rabitq & \cellcolor{buildcol}Encoding & \textbf{0.0443} & \textbf{0.104} & 0.0947 & \textbf{0.647} & \textbf{0.249} & 0.443 \\
\hline
\multirow{2}{*}{\saq} & \cellcolor{buildcol}Encoding & 1.17 & 3.34 & 1.52 & 13.8 & 13.5 & 23.9 \\
\cline{2-8}
 & \cellcolor{pqcol}PCA & 5.62 & 17.2 & 12.9 & 250 & 92.5 & 302 \\
\hline
\multirow{2}{*}{\texttt{MRQ}} & \cellcolor{buildcol}Encoding & 2.17 & 3.63 & 3.93 & 26.9 & 13.1 & 45.9 \\
\cline{2-8}
 & \cellcolor{pqcol}PCA & 5.62 & 17.2 & 12.9 & 250 & 92.5 & 302 \\
\hline
\turboquant & \cellcolor{buildcol}Encoding & 0.498 & 1.28 & 0.625 & 7.70 & 1.95 & 7.71 \\
\hline
\multirow{2}{*}{\pq} & \cellcolor{buildcol}Encoding & 0.460 & 0.802 & 1.12 & 9.00 & 4.07 & 6.39 \\
\cline{2-8}
 & \cellcolor{pqcol}\pq train & 1.73 & 3.00 & 3.53 & 20.7 & 14.1 & 27.5 \\
\hline
\multicolumn{2}{c|}{\cellcolor{ivfcol}IVF train} & 23.2 & 35.3 & 44.1 & 66.1 & 159 & 255 \\
\bottomrule
\end{tabular}}
\vspace{-0.1in}
\end{table}

\subsection{Index Overhead}
\label{sec:exp:index}
Table~\ref{tab:build-time} and Table~\ref{tab:index-size} report the index construction time and the storage and query-memory costs, respectively.
In terms of construction time, we report the time by stage.
It can be seen that \ourMethod achieves encoding time comparable to \rabitq, with the two methods alternating as the fastest across the six datasets.
Although both \ourMethod and \pq quantize each subvector to its nearest codeword, \pq needs to compute and compare distances to all codewords in the corresponding codebook, whereas \ourMethod exploits the structure of its codebook to directly construct the nearest codeword candidates, substantially reducing the cost of codeword identification.
Consequently, \ourMethod reduces encoding time by 89.8\% relative to \pq on average across the six datasets.
{For index size, we count the packed codes (i.e., Code), auxiliary data (i.e., Extra), and the full-precision vectors separately.
On \glove and \tin, we also report the query process's peak resident set size (RSS), with the compressed index in memory and the full-precision vectors either on SSD or in RAM.}
\ourMethod remains close to the most storage-efficient baseline, \pq. The extra storage over \pq accounts for only about 0.89\% of the raw-vector storage on average, mainly due to the data norms maintained for distance estimation.
Overall, \ourMethod achieves improved query performance and better accuracy without introducing substantial index construction or storage overhead.

\begin{table}[t]
\centering
\caption{{Index size and peak query RSS (MiB).}}
\vspace{-0.10in}
\label{tab:index-size}
\begingroup
\fontsize{6.5}{8}\selectfont
\setlength{\tabcolsep}{0.80pt}
\renewcommand{\arraystretch}{1.04}
\resizebox{\columnwidth}{\height}{%
\begin{tabular}{c|rrrr|rrrr|rr|rr|rr|rr}
\toprule
\multirow{3}{*}{Method} & \multicolumn{4}{c|}{\glove} & \multicolumn{4}{c|}{\tin} & \multicolumn{2}{c|}{\sift} & \multicolumn{2}{c|}{\deep} & \multicolumn{2}{c|}{\gist} & \multicolumn{2}{c}{\openai} \\
\cline{2-17}
 & \cellcolor{buildcol} & \cellcolor{buildcol} & \multicolumn{2}{c|}{\cellcolor{pqcol}Peak RSS} & \cellcolor{buildcol} & \cellcolor{buildcol} & \multicolumn{2}{c|}{\cellcolor{pqcol}Peak RSS} & \cellcolor{buildcol} & \cellcolor{buildcol} & \cellcolor{buildcol} & \cellcolor{buildcol} & \cellcolor{buildcol} & \cellcolor{buildcol} & \cellcolor{buildcol} & \cellcolor{buildcol} \\
\cline{4-5}\cline{8-9}
 & \cellcolor{buildcol}\multirow{-2}{*}{Code} & \cellcolor{buildcol}\multirow{-2}{*}{Extra} & \cellcolor{pqcol}SSD & \cellcolor{pqcol}RAM & \cellcolor{buildcol}\multirow{-2}{*}{Code} & \cellcolor{buildcol}\multirow{-2}{*}{Extra} & \cellcolor{pqcol}SSD & \cellcolor{pqcol}RAM & \cellcolor{buildcol}\multirow{-2}{*}{Code} & \cellcolor{buildcol}\multirow{-2}{*}{Extra} & \cellcolor{buildcol}\multirow{-2}{*}{Code} & \cellcolor{buildcol}\multirow{-2}{*}{Extra} & \cellcolor{buildcol}\multirow{-2}{*}{Code} & \cellcolor{buildcol}\multirow{-2}{*}{Extra} & \cellcolor{buildcol}\multirow{-2}{*}{Code} & \cellcolor{buildcol}\multirow{-2}{*}{Extra} \\
\hline
\hline
\scriptsize \ourMethod & 37.1 & 19.5 & \textbf{101.1} & \textbf{1016.2} & 229.6 & 78.0 & \textbf{352.1} & \textbf{7695.3} & 15.5 & 15.9 & 31.0 & 16.5 & 116.3 & 19.2 & 185.8 & 21.4 \\
\hline
\scriptsize \rabitq & 37.1 & 19.5 & 150.8 & 1066.2 & 229.6 & 78.0 & 637.6 & 7981.5 & 15.5 & 15.9 & 31.0 & 16.5 & 116.3 & 19.2 & 185.8 & 21.4 \\
\hline
\scriptsize \saq & 36.8 & 43.4 & 127.0 & 1041.6 & 229.1 & 252.2 & 528.1 & 7871.5 & 23.0 & 35.7 & 38.3 & 37.0 & 115.1 & 62.8 & 168.9 & 90.0 \\
\hline
\scriptsize \texttt{MRQ} & 27.3 & 19.3 & 135.0 & 1050.1 & 228.9 & 78.9 & 656.2 & 8000.2 & 15.3 & 15.9 & 30.5 & 16.8 & 114.4 & 26.1 & 182.9 & 39.3 \\
\hline
\scriptsize \turboquant & 28.5 & 11.2 & 423.9 & 1335.4 & 228.9 & 45.0 & 2335.2 & 9661.0 & 15.3 & 9.2 & 30.5 & 9.8 & 114.4 & 15.9 & 182.9 & 23.6 \\
\hline
\scriptsize \pq & 28.5 & 10.1 & 108.9 & 1023.7 & 228.9 & 40.0 & 362.4 & 7705.5 & 15.3 & 8.3 & 30.5 & 8.9 & 114.4 & 12.3 & 182.9 & 15.1 \\
\hline
\cellcolor{ivfcol}\scriptsize Raw vectors & \multicolumn{4}{c|}{910.6} & \multicolumn{4}{c|}{7324.2} & \multicolumn{2}{c|}{488.3} & \multicolumn{2}{c|}{976.6} & \multicolumn{2}{c|}{3662.1} & \multicolumn{2}{c}{5853.5} \\
\bottomrule
\end{tabular}}
\endgroup
\end{table}

\subsection{Scalability}
\label{sec:exp:analysis}
\begin{figure}[ht]
\centering
\captionsetup{position=bottom,skip=4pt}
\includegraphics[width=\columnwidth]{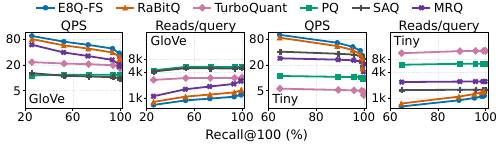}
\vspace{-0.2in}
\caption{{Disk-resident query performance.}}
\vspace{-0.1in}
\label{fig:ssd-qps-io}
\end{figure}

{
\noindent \textbf{Disk-Resident Search.}
Figure~\ref{fig:ssd-qps-io} reports QPS and the number of 4\,KB SSD page reads per query at matched recall on \glove and \tin with the full-precision vectors on SSD and the compressed indexes in RAM.
\ourFS achieves the highest QPS at matched recall across the range shared by all methods on each dataset.
Relative to the fastest baseline at each recall, it delivers 19.9\% higher throughput and requires 18.1\% fewer page reads on average, showing that \ourFS retains its advantage under memory constraints.
}

\begin{figure}[ht]
    \vspace{-0.1in}
    \centering
    \includegraphics[width=\linewidth]{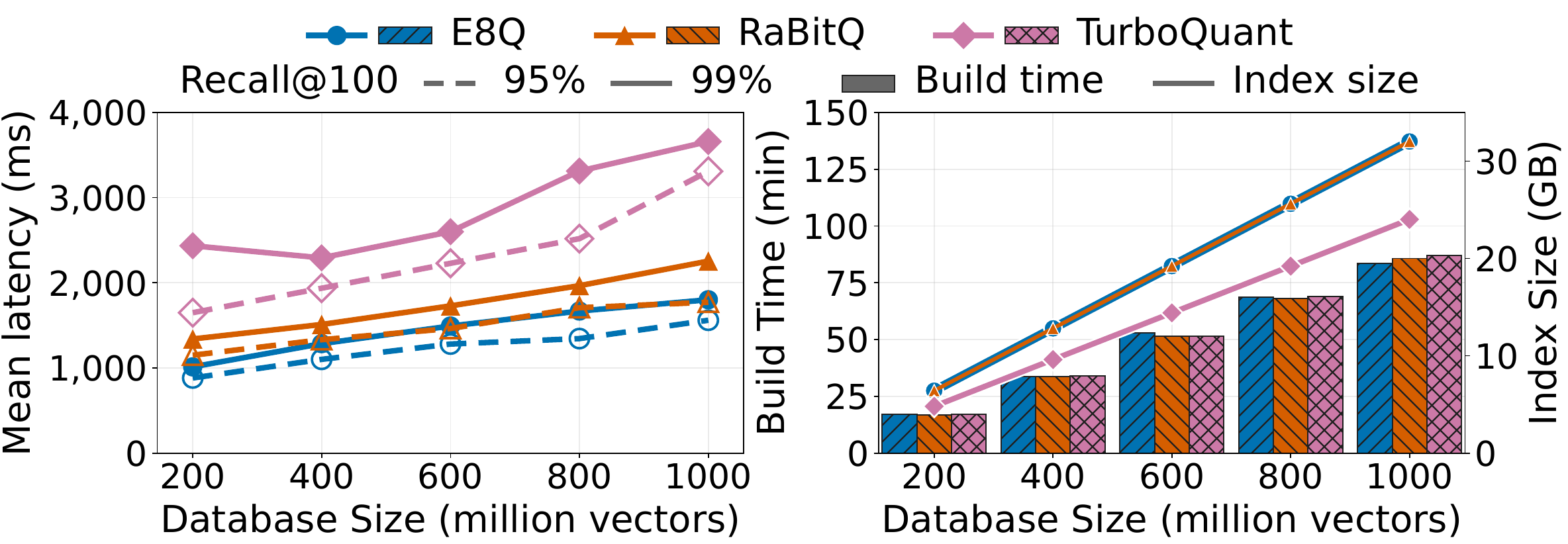}
    \vspace{-0.3in}
    \caption{Query latency, build time, and index size for \ourMethod, \rabitq, and \turboquant on SIFT1B (200M--1B).}
    \vspace{-0.1in}
    \label{fig:scalability}
\end{figure}

\noindent \textbf{Effect of Data Size.}
Figure~\ref{fig:scalability} evaluates the scalability of \ourMethod across database sizes by reporting query latency at different recall targets, index construction time, and storage footprint, {with \rabitq and \turboquant shown for reference}.
{All three methods use the same $16,384$ IVF clusters. \ourMethod and \rabitq use adaptive refinement, and \turboquant uses a shortlist size calibrated to 99.5\% recall at each scale.}
As the data size increases from 200M to 1B vectors, {\ourMethod maintains the lowest mean query latency at both recall targets. At 1B and 99\% recall, \ourMethod reduces latency by 20.1\% relative to \rabitq and by 50.8\% relative to \turboquant.}
Meanwhile, the index construction time and storage footprint of \ourMethod grow nearly linearly with data size.
These results demonstrate that \ourMethod scales predictably to billion-scale without abnormal performance degradation.

\section{Related Work}
\label{sec:related-work}
\noindent
We categorize existing vector quantizers by their dominant structures into \emph{scalar quantization}~\cite{SQ,LVQ,turboquant,lvq-stream}, \emph{product quantization}~\cite{pq,OPQ,AQ,CQ,LSQpp,RQ}, and \emph{directional quantization}~\cite{RaBitQ,RaBitQ2,SAQ}.

\noindent
\textbf{Scalar Quantization.}
Scalar quantization (SQ)~\cite{SQ} independently maps each floating-point coordinate to a scalar value, enabling simple encoding and distance estimation. LVQ~\cite{LVQ} improves this design by adapting the quantization range per vector to better match its local value distribution. TurboQuant~\cite{turboquant} further combines random rotation and non-uniform scalar quantization, achieving theoretically near-optimal distortion. However, scalar methods remain coordinate-wise and cannot jointly exploit cross-dimensional structure. They also lack direct guarantees on estimation accuracy and require at least 1 bpd, precluding sub-bit quantization.

\noindent
\textbf{Product Quantization.}
PQ~\cite{pq} partitions vectors into several subvectors,
learns a codebook per subspace, and encodes each subvector by its
nearest-codeword ID, enabling flexible compression and LUT-based
distance estimation. OPQ~\cite{OPQ} learns a rotation to align data
with the partitioning and reduce error. AQ~\cite{AQ} sums codewords
from multiple learned codebooks, increasing representation capacity
but complicating encoding. Despite flexible bit budgets and joint
quantization, these methods incur training overhead, depend on the
training distribution, and lack the quantization-similarity and optimum guarantees.

\noindent
\textbf{Directional Quantization.}
Directional quantizers store vector magnitudes separately and quantize normalized directions on the unit sphere. RaBitQ~\cite{RaBitQ} applies random rotation and encodes directions by their nearest hypercube vertices' signs at 1 bpd, supporting FastScan and unbiased distance estimation with a provable error bound.
{SAQ~\cite{SAQ} and MRQ~\cite{MRQ} use learned PCA preprocessing, incurring extra training overhead. SAQ allocates bits across coordinate segments and adjusts codes, while MRQ combines RaBitQ-style quantization in a reduced subspace with residual statistics.}
{
These methods offer limited quantization similarity or require data-dependent training, leaving native, training-free sub-bit quantization across all dimensions unaddressed. They also do not quantify their gap to the optimum.}

{Other relevant methods include BlockQuant~\cite{block-sphere}, which optimizes block centroids for ANNS and LLM KV-cache compression, and QuIP\#~\cite{QuIPsharp}, which uses E8P codebooks for LLM weight compression. Both operate at $\geq 1$ bpd. Neither addresses native sub-bit quantization for FastScan-accelerated ANNS or establishes similarity and optimality guarantees, which are the focus of this work.}


\section{Conclusion and Discussion}
{This paper presents \ourMethod, a low-bit directional quantizer for efficient vector search, together with a FastScan-friendly variant and native support for sub-bit extension.} Extensive experiments validate our theoretical analysis and the effectiveness of \ourMethod.

To date, \ourMethod is designed primarily for low-bit quantization, but it can be extended to higher bit rates through residual quantization, where additional bits are used to encode the residual between the original vector and this approximation. We leave the development of a native high-bit design that fully exploits the geometric advantages of the $E_8$ lattice to future work.


\clearpage

\balance
\bibliographystyle{ACM-Reference-Format}
\bibliography{reference}
\balance










\end{CJK*}
\end{document}